\documentclass[%
superscriptaddress,
reprint,
nofootinbib,
 amsmath,amssymb,
aps,
prx,
onecolumn,
]{revtex4-2}

\usepackage{amsfonts}
\usepackage{amssymb}
\usepackage{graphicx}
\usepackage{dcolumn}
\usepackage{bm}

\usepackage{verbatim} 
\usepackage[english]{babel}

\usepackage[
    colorlinks=true,
    linkcolor=blue,
    urlcolor=blue]{hyperref}

\usepackage[capitalize]{cleveref}
\usepackage{ulem}
\usepackage{soul} 
\crefname{section}{Sec.}{Secs.}
\Crefname{section}{Sec.}{Secs.}
\crefname{appendix}{App.}{Apps.}
\Crefname{appendix}{App.}{Apps.}
\Crefname{figure}{Fig.}{Figs.}
\crefname{figure}{Fig.}{Figs.}
\creflabelformat{equation}{(#2#1#3)}

\usepackage[section]{placeins} 
\usepackage[utf8]{inputenc} 
\usepackage{orcidlink}

\usepackage[ruled]{algorithm2e}

\usepackage{xcolor}

\usepackage{xspace} 

\def\prn#1{{\left(#1\right)}}

\def\sbrk#1{{\left[#1\right]}}

\def\bra#1{{\langle#1|}}

\def\cg(#1,#2)(#3,#4)(#5,#6){\bra{#1,#2,#3,#4}#5,#6\rangle}

\def\ts#1{{_{\mbox{\scriptsize #1}}}}

\def\bs{\boldsymbol}
\def\mc{\mathcal}
\newcommand\blfootnote[1]{%
  \begingroup
  \renewcommand\thefootnote{}\footnote{\hspace{-1.5em}#1}%
  \addtocounter{footnote}{-1}%
  \endgroup
}
\makeatletter
\AtBeginDocument{\let\bibinfo@language\@gobble}
\makeatother

\begin{document}

\title{Searching for electron-coupled dark matter with an ultrasensitive superconducting magnetometer}
\author{Ernst David Herbschleb\orcidlink{0000-0001-7579-1765}}
\email{david.herbschleb@kek.jp}
\affiliation{International Center for Quantum-field Measurement Systems for Studies of the Universe and Particles (QUP), High Energy Accelerator Research Organization (KEK), 1-1 Oho, Tsukuba, Ibaraki 305-0801, Japan}

\author{Daniel Gavilan-Martin\orcidlink{0009-0007-9321-1876}}
\email{gaviland@uni-mainz.de}
\affiliation{Johannes Gutenberg-Universit\"at Mainz, 55128 Mainz, Germany}
\affiliation{Helmholtz Institute Mainz, 55099 Mainz, Germany} 
\affiliation{GSI Helmholtzzentrum für Schwerionenforschung GmbH, 64291 Darmstadt, Germany}

\author{Rainer K\"orber\orcidlink{0000-0001-7052-5134}}
\affiliation{Physikalisch-Technische Bundesanstalt, 10587 Berlin, Germany}

\author{Elektra Dakogiannis}
\affiliation{Johannes Gutenberg-Universit\"at Mainz, 55128 Mainz, Germany}
\affiliation{Helmholtz Institute Mainz, 55099 Mainz, Germany} 

\author{Younggeun Kim}
\altaffiliation[Present address: ]{Dark Matter Axion Group, Institute for Basic Science, Daejeon 34126, Republic of Korea}
\affiliation{Johannes Gutenberg-Universit\"at Mainz, 55128 Mainz, Germany}
\affiliation{Helmholtz Institute Mainz, 55099 Mainz, Germany}

\author{Derek F. Jackson Kimball\orcidlink{0000-0003-2479-6034}}
\affiliation{Department of Physics, California State University – East Bay, Hayward, CA 94542, USA}
 
\author{Norikazu Mizuochi\orcidlink{0000-0003-3099-3210}}
\affiliation{Institute for Chemical Research, Kyoto University, Gokasho, Uji, Japan}
\affiliation{Center for Spintronics Research Network, Kyoto University, Uji, Japan}
\affiliation{International Center for Quantum-field Measurement Systems for Studies of the Universe and Particles (QUP), High Energy Accelerator Research Organization (KEK), 1-1 Oho, Tsukuba, Ibaraki 305-0801, Japan}

\author{Dmitry Budker\orcidlink{0000-0002-7356-4814}}
\affiliation{Johannes Gutenberg-Universit\"at Mainz, 55128 Mainz, Germany}
\affiliation{Helmholtz Institute Mainz, 55099 Mainz, Germany} 
\affiliation{GSI Helmholtzzentrum für Schwerionenforschung GmbH, 64291 Darmstadt, Germany}
\affiliation{Department of Physics, University of California, Berkeley, CA 94720, USA}

\author{Arne Wickenbrock\orcidlink{0000-0001-5540-7519}}
\affiliation{Johannes Gutenberg-Universit\"at Mainz, 55128 Mainz, Germany}
\affiliation{Helmholtz Institute Mainz, 55099 Mainz, Germany} 
\affiliation{GSI Helmholtzzentrum für Schwerionenforschung GmbH, 64291 Darmstadt, Germany}

\blfootnote{$^{*,\dagger}$\,These authors contributed equally to this work.}

\begin{abstract}
Dark matter may consist of ultra-light particles such as axions or axion-like particles (ALP). The gradient of the ALP field acts on electron spins as an oscillating pseudomagnetic field. Most experiments probe this interaction through the spins of the sensor itself. In our work, the soft-ferromagnet inner-layer of a magnetically shielded room transduces the ALP field into a real magnetic field. The transduction efficiency is close to unity at low frequencies and drops at higher frequencies. We search for this field with a superconducting quantum interference device (SQUID) magnetometer at the Physikalisch-Technische Bundesanstalt in Berlin. We record eleven 6.5-hour runs, timed to the daily maxima of the sensitivity, with a noise floor down to 105\,aT\,Hz$^{-1/2}$. We analyse frequencies from 10\,Hz to 4\,MHz, covering over five orders of magnitude in a broadband search for ALPs (from $4.1\times10^{-14}$ to $1.7\times10^{-8}$\,eV). Our statistical treatment considers the stochasticity of the ALP field and its time dependence. We find no evidence for dark matter and exclude the ALP--electron coupling down to $g_\text{ae} > 1.0 \times 10^{-10}$ at 95\% confidence, which is up to two orders of magnitude below previous laboratory limits. With feasible sensor upgrades, the method could surpass current astrophysical bounds.

\end{abstract}

\maketitle

\section*{Introduction}
Astrophysical and cosmological observations suggest that approximately 85\% of the matter in the Universe is invisible dark matter (DM), whose presence is revealed through its gravitational influence on visible matter. 
Despite its apparent central role in the formation and evolution of cosmic structure, the particle nature of DM and its possible nongravitational interactions remain unknown. 
Identifying such interactions would establish a direct connection between DM and the Standard Model (SM) and could reveal the existence of new fundamental particles. 
Ultralight bosons, including the quantum chromodynamics (QCD) axion and related axion-like particles (ALPs), are particularly well-motivated DM candidates: the QCD axion addresses the strong-CP problem [i.e., the absence of charge-parity (CP) violation in the strong sector of the SM], while ALPs are ubiquitous features of theoretical extensions of the Standard Model such as string theory.
Hereafter we use the term ALPs to refer to both the QCD axion and ALPs. If ALPs constitute the majority of the mass in the dark-matter halo, their large occupation number causes them to behave as a coherent oscillating field that can be searched for using terrestrial sensors \cite{kimball2022search,chadha2022axion,adams2022axion,Arza:2026rsl}.

\begin{figure*}[ht]
	\includegraphics[width=\textwidth]{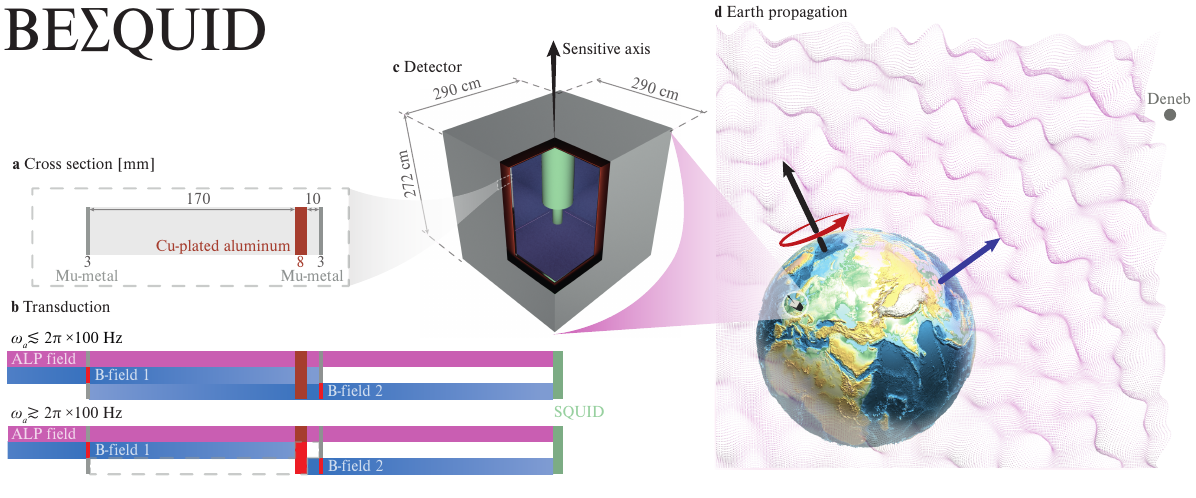}
	\caption{Schematics of the $BE\Sigma$QUID experiment. \textbf{a}, The cross-section of the magnetically shielded environment in Berlin. Visible are the two mu-metal layers (outside and inside), with the copper-plated aluminium (CPA) layer in between.  \textbf{b},\,Transduction of the ALP field into a real magnetic field. The ALP field (orchid) passes through all shielding layers unattenuated. It does, however, induce real magnetic fields in the outer and inner mu-metal layers (B-field~1 and B-field~2 in blue, drawn offset for clarity; the shield layers relevant in each regime are highlighted in red). Each induced field extends to both sides of its mu-metal layer and varies only slowly on the length scale of the shield. For $\omega_a \lesssim 2\pi \times 100$\,Hz (top), the skin depth in CPA exceeds the 8\,mm thickness of the CPA layer, so B-field~1 passes through the CPA and is screened only by the inner mu-metal layer. For $\omega_a \gtrsim 2\pi \times 100$\,Hz (bottom), the skin depth falls below 8\,mm, and the fields induced in the outer and inner mu-metal layers no longer pass through the CPA. The differences are indicated with a dashed line in the bottom plot. In both regimes, the SQUID inside the shield measures B-field~2, which is induced in the inner mu-metal layer. \textbf{c}, The magnetically shielded room with dimensions, and position of the SQUID-containing cryostat in green. The sensitive axis, i.e. the normal to the pick-up coil plane is vertical and indicated with an arrow.  \textbf{d}, Earth movement through the stochastic bosonic background (in orchid). The solar system's velocity vector in the Milky Way points towards Deneb in the constellation Cygnus. The magnetically shielded room in Berlin in indicated as well as Earth rotation axis.} 
    \label{fig:BESQUID Schematic}
\end{figure*}

The ALP-gradient interaction provides one such search channel through the coupling of the ALP-field to fermion spins \cite{graham2013new,Pos13}.
In the nonrelativistic limit, the ALP-gradient interaction manifests as an oscillating pseudomagnetic field $\bs{B}_a$ acting on fermion spins \cite{budker2014proposal,stadnik2014axion,graham2018spin,dror2023sensitivity}.
A large class of experiments aims to directly detect this field through spin precession, spin resonance, or torque measurements, see for example, Refs.\,\cite{Terrano:2015sna,terrano2019constraints,lee2023laboratory,Crescini:2023zyl,gavilan2025searching}, and references therein.
Here we pursue a complementary approach proposed in Ref.\,\cite{jackson2016magnetic} and further developed in Refs.\,\cite{gao2025focusing,Kang:2026fry}. Figure \ref{fig:BESQUID Schematic} illustrates the mechanism. A soft magnetic material is used to transduce the ALP-induced torque on electron spins into a {\it{real}} magnetic field that can be measured with a {\it{non-electron-spin-based}} magnetometer, in our case a superconducting quantum interference device (SQUID). This approach opens searches for electron-coupled ALPs to these most sensitive broadband magnetometers.

This manuscript is organised as follows. At first, we describe the transduction mechanism of the ALP background field into a real magnetic field in a magnetically shielded environment, then we present the search for ALPs using the setup in Berlin and finally we conclude. Unless otherwise specified, we use natural units $\hbar = c = 1$.

\subsection*{ALP-gradient interaction as an effective pseudomagnetic field}

The ALP-electron gradient coupling is a derivative coupling of the ALP field $a$ to the electron axial current,
\begin{align}
J^\mu = \bar{\psi}_e \gamma^\mu \gamma_5 \psi_e\,,
\end{align}
where $\gamma^\mu$ and $\gamma_5$ are Dirac matrices and $\psi_e$ is the electron Dirac field \cite{ParticleDataGroup:2024v6}. 
The ALP-electron gradient interaction is described by the Lagrangian
\begin{align}
\mc{L}_\text{ae} & = \frac{\mc{C}_\text{ae}}{2f_a} J^\mu (\partial_\mu a) = \frac{g_\text{ae}}{2m_e}(\partial_\mu a)\,\bar{\psi}_e \gamma^\mu \gamma_5 \psi_e\,,
\label{eq:Lae}
\end{align}
where $g_\text{ae} \equiv \mc{C}_\text{ae}m_e/f_a$ is the dimensionless ALP-electron coupling constant, $\mc{C}_{ae}$ is the dimensionless, model-dependent Wilson coefficient, and $f_a$ is the global symmetry breaking scale associated with the ALP field \cite{ParticleDataGroup:2024v6}.
At leading order in the nonrelativistic expansion, the spin-dependent ALP-gradient interaction Hamiltonian is \cite{afach2024can}
\begin{align}
\mc{H}_\text{ae} \approx - \frac{g_\text{ae}}{2m_e} \prn{\bs{\nabla} a} \cdot \bs{\sigma} = - \frac{g_\text{ae}}{m_e}\, \prn{\bs{\nabla} a} \cdot \bs{S} = -\gamma_e \bs{B}_a \cdot \bs{S}\,,
\label{eq:Hamiltonian}
\end{align}
where $m_e$ is the electron mass, $\bs{\sigma}$ is the vector of Pauli matrices, $\bs{S} = \bs{\sigma}/2$ is the electron spin, $\gamma_e=-g_e\mu_B$ is the electron gyromagnetic ratio with $g_e \approx 2$ being the electron $g$-factor and $\mu_B$ being the Bohr magneton, and 
\begin{align}
\bs{B}_a \equiv \frac{g_\text{ae}}{m_e \gamma_e}\bs{\nabla} a
\label{eq:Ba}
\end{align}
is the ALP-gradient-induced pseudomagnetic field (the sign is by convention and can be absorbed into the phase of the oscillating pseudomagnetic field).

If the ALP constitutes the local DM density, then over laboratory scales it behaves as an oscillating field with large occupation number \cite{foster2018revealing,centers2021stochastic,lisanti2021stochastic,gramolin2022spectral}, and the average ALP field amplitude is $a_0 \approx \sqrt{2\rho\ts{DM}}/m_a$ where $\rho\ts{DM}$ is the local dark-matter density and $m_a$ is the ALP mass.
The resulting effective pseudomagnetic field can be written as the sum over the matter waves of the constituting ALPs \cite{foster2018revealing}
\begin{align}
\bs{B}_a\prn{\bs{r},t}
& = \frac{g_\text{ae}}{m_e \gamma_e} \sum_n a_n \bs{k}_n \cos(\omega_n t - \bs{k}_n\cdot\bs{r} + \phi_n) \\
& \approx \frac{g_\text{ae}}{m_e \gamma_e} a_0\bs{k}_a  \cos(\omega_a t - \bs{k}_a\cdot\bs{r} + \phi_0)  = \frac{g_\text{ae}}{m_e \gamma_e} \sqrt{2\rho\ts{DM}}\,\bs{v}_a \cos(\omega_a t - \bs{k}_a\cdot\bs{r} + \phi_0)\,,
\label{eq:Ba_general}
\end{align}
where $a_n$, $\omega_n$, $\bs{k}_n$, and $\phi_n$ are the amplitude, frequency, wave vector, and phase of the $n^{\rm th}$ ALP particle, respectively, $\omega_a \approx m_a$ is the ensemble-averaged ALP field frequency, close to the ALP Compton frequency, $\bs{v}_a$ is the average dark-matter velocity in the laboratory frame, $\bs{k}_a = m_a\bs{v}_a$ is the ensemble-averaged ALP field wave vector, and $\phi_0$ is a random phase.
The characteristic amplitude of the pseudomagnetic field is 
\begin{align}
\left| \bs{B}_a \right| = B_a \approx \prn{\frac{g_\text{ae}}{10^{-13}}} \times \sqrt{\frac{\rho\ts{DM}}{0.4\,{\rm{GeV/cm^3}}}} \times \prn{\frac{|\bs{v_a}|}{v_0}} \times 3 \times 10^{-21}\,\sbrk{\rm{T}}\,,
\label{eq:conversion}
\end{align}
where $g_\text{ae}$ is compared to a benchmark value of $10^{-13}$ (the strongest astrophysical constraint on $g_\text{ae}$ based on limits on energy loss from the cores of red giant stars \cite{capozzi2020axion}), $\rho\ts{DM}$ and $|\bs{v}_a|$ are referenced to the estimated DM density in the Milky Way ($\approx 0.4\,{\rm{GeV/cm^3}}$) and relative velocity at the position of the Earth assuming the standard halo model with virial velocity $v_0=220$\,km/s \cite{adams2022axion,ParticleDataGroup:2024v6} (although other models can be considered \cite{Sikivie:1997ng,OHare:2023rtm}).

It is important to note that the underlying assumptions in the standard halo model, i.e., DM density, DM velocity distribution and the (lack of) correlation between individual ALP DM particles, determine the spectral properties and the stochastic nature of the ALP DM signal. The power of the signal concentrates in a narrow frequency range (quality factor $Q \sim 10^6$) above the rest mass of the ALP DM components, resulting in a specific coherence time and length. The average lineshape of gradient coupled ALP DM assuming the standard halo model (SHM) has been calculated in \cite{gramolin2022spectral,lisanti2021stochastic} and the stochastic nature of a detection is well known \cite{foster2018revealing, centers2021stochastic}: the interference of many uncorrelated bosons manifests, even in the absence of technical noise, in a random amplitude and a random phase of the oscillating signal fluctuating over time. Nevertheless, many searches e.g.\cite{Brubaker:2017rna,abel2017search,garcon2019constraints,wu2019search,Gramolin:2020ict}, assume a constant signal amplitude, which can overestimate constraints by up to an order of magnitude for measurement times below the coherence time \cite{centers2021stochastic}; averaging over many coherence times reduces, but does not remove, this effect. Properly accounting for this stochasticity requires a combination of the probability distributions of noise and ALP DM signal at the amplitude level. Considering this, we derive an analysis procedure to set constraints in the absence of a detection in the Methods section and in Appendix \ref{AS:analysis}.

\subsection*{A magnetic shield as a dark matter transducer}

In Ref.\,\cite{jackson2016magnetic}, the response of magnetic shields to exotic spin-dependent interactions was considered.
One of the key distinctions is between shielding mechanisms based on charge motion and shielding mechanisms based on electron-spin magnetisation.
For superconducting shielding, the Meissner effect arises from screening currents. 
For conductive shielding of AC magnetic fields, the relevant mechanism is electromagnetic induction and the resulting eddy currents. 
In both cases, the shielding is produced by charge motion rather than by direct coupling to intrinsic electron spin. 
Therefore, an exotic field coupling only to electron spin, such as that considered in the present experiment, generates {\it{no response}} of a (super)conducting shield \cite{jackson2016magnetic}. 

Soft ferromagnets (and ferrimagnets) are different. 
The basis of the magnetic shielding mechanism in this case is the response of electron spins to applied magnetic fields: the spin polarisation of the shields changes in such a way as to generate a magnetic field in the shield interior that (mostly) cancels the applied field.
An exotic interaction that acts like a pseudomagnetic field on electron spins can also drive the material magnetisation and thereby generate a real magnetic field in the shielded volume.
Note that, by choosing the right geometry, the real induced magnetic field can, in fact, be enhanced \cite{jackson2016magnetic}; this is the main idea behind flux concentration (see, for example, Ref.\,\cite{clarke2004squid}).

The central qualitative conclusion of Ref.\,\cite{jackson2016magnetic} is therefore directly relevant to our present experiment: for an exotic field coupled to electron spin, soft ferromagnetic shields are expected to generate an induced interior field that approximately compensates the effect of the exotic field on electron spins.
In the Methods section and in Appendix~\ref{AS:transduction}, we develop a model for the conversion of an ALP-gradient-induced pseudomagnetic field $\bs{B}_a$ into a real magnetic field inside a magnetically shielded room (MSR). The room has an innermost magnetic shield layer that is a soft ferromagnetic material (mu-metal). 
The result of our analysis is a frequency-dependent transfer function $\mc{T}(\omega)$ defined by the relationship
\begin{align}
\bs{B}\ts{SQUID}(\omega) = \mc{T}(\omega)\bs{B}_a(\omega)\,,
\label{eq:transfer-function-definition}
\end{align}
where $\bs{B}\ts{SQUID}(\omega)$ is the real magnetic field at frequency $\omega$ measured by our SQUID placed in the centre of the MSR.

Two results of this analysis are central. First, in the quasistatic limit the transfer function can be obtained directly from the ordinary shielding factor $S$ of the MSR for real fields: for a magnetic shield with linear response, $\mc{T}(\omega \rightarrow 0)=-(1-1/S)$, i.e., the induced field is equal and opposing the pseudomagnetic field up to a correction $1/S$ (see Appendix~\ref{AS:transduction}). 
For the ZUSE MSR at the Physikalisch-Technische Bundesanstalt (PTB) in Berlin used in our experiment, the measured quasistatic shielding factor gives $|\mc{T}| \approx 1$. 
Second, there is an additional effect that becomes relevant at higher frequencies: the magnetic field generated by the pseudomagnetic field in the conducting mu-metal is screened.
The eddy currents of the shield confine the induced magnetisation to a layer of thickness on the order of the skin depth, which, at high frequencies, becomes  much smaller than the wall thickness and suppresses the transduction efficiency.
For the PTB ZUSE MSR, at $\approx$\,MHz, the transduction is suppressed by one order of magnitude.
Note that $\bs{B}_a$ is not itself screened, what is screened by the eddy currents is the induced magnetic field generated by the electron-spin response in the shield.

\section*{Broadband search for electron coupled dark matter}

For our ALP DM search, we use an ultra-sensitive SQUID system  operated in the PTB ZUSE MSR and described in detail in the Methods section.
The sensing SQUID is housed in a superconducting shield. It is inductively coupled to a magnetometer pick-up coil placed outside of this superconducting shield. The sensitive axis of the system points towards the zenith, see \cref{fig:BESQUID Schematic}.

\begin{figure*}[ht]
	\includegraphics{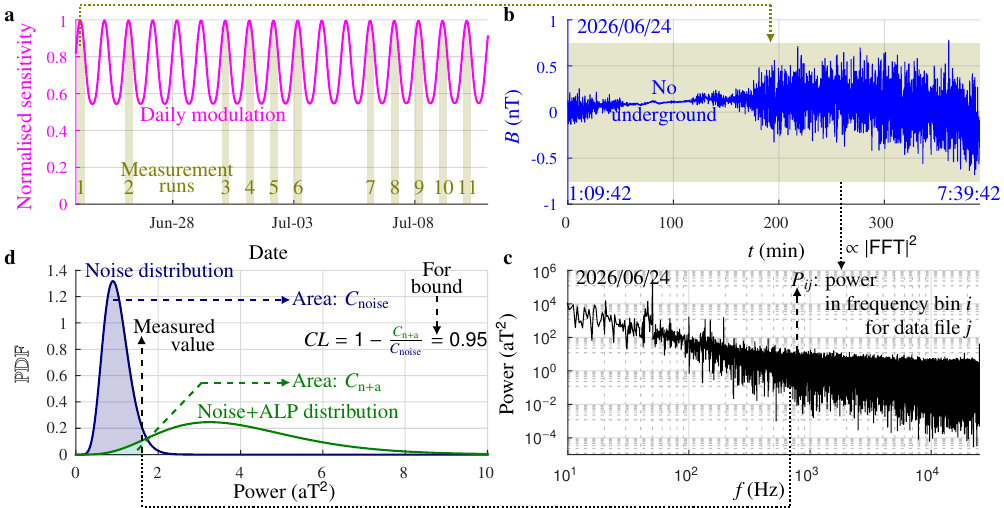}
	\caption{Data acquisition and analysis schematics. \textbf{a}, The magenta curve represents the normalised sensitivity of the $BE\Sigma$QUID experiment over time. The sensitivity is modulated by the rotation of the Earth. Data acquisition intervals are indicated by the numbered khaki bands around the maxima. \textbf{b}, Example time trace (measured magnetic field vs time) for one of the low-frequency data sets spanning $6.5$ hours. \textbf{c}, Power spectrum for the data set from (\textbf{b}). Low frequencies ($\lesssim 500$\,Hz) are dominated by technical $1/f$ noise. \textbf{d}, Exclusion method. The noise distribution (blue) is estimated from the data. The ALP DM signal is chosen such that the noise-plus-ALP distribution (green) fulfils the CLs method condition \cite{Read2000Bounds} (indicated in the plot) to set bounds.}
    \label{fig:daily modulation timeseries CLS}
\end{figure*}

We perform $11$ data runs of $390$ minutes each. The gradient coupling depends on the ALP DM velocity distribution in the direction of the sensitive axis, which is annually and daily modulated.
For the best sensitivities, the measurement intervals are centred around the time when the projection of the sensitive axis along the Earth velocity vector is maximised, see \cref{fig:daily modulation timeseries CLS}\,a.
The SQUID signal is collected via two different analogue-to-digital conversion (ADC) cards, one sampling the data at $50$~kHz and one at $10$~MHz.
The former collects $390$ minutes in a single file ($11$ files total), an example time trace is given in \cref{fig:daily modulation timeseries CLS}\,b, while the latter stores the result per minute ($4{,}290$ files total).\footnote{This allows both coherent averaging of the low-frequency data and extending the frequency range of the experiment, while keeping all files to a manageable size ($<5$\,GB). The nominal coherence time of ALP DM with frequency $f_a=25$\,kHz, corresponding to the Nyquist frequency of the $50$~kHz ADC, is $\tau\approx 10^{6}/f_a \approx 40$\,s, less than the shorter file duration (1\,min).}

We briefly describe the analysis here, details are in the Methods Section and in Appendix~\ref{ASS:model}. First, we Fourier transform each data file, resulting in a complex amplitude spectrum. We then construct the power spectrum by adding the square of both quadratures. An example for a low-frequency power spectrum is plotted in \cref{fig:daily modulation timeseries CLS}c.

The power of potential ALP DM is spread over several adjacent frequency bins following a specific lineshape \cite{gramolin2022spectral,lisanti2021stochastic}. We apply a matched filter \cite{turin1960introduction} and use weights corresponding to the lineshape of the ALP DM to obtain a single power per ALP DM frequency candidate $f_a$.
The lineshape depends on the angle between the detector's sensitive axis and the Earth velocity in the Milky Way, which change with the movement of the Earth, see Eq.~\eqref{eq:lineshape_grad}. The weights used for individual frequency bins and also for each different data file reflect this modulation, see Appendix\,\ref{AS:analysis} Eq.\,\eqref{eq:kappa}.

\begin{figure}[ht]
	\centering
	\includegraphics[width=.48\linewidth]{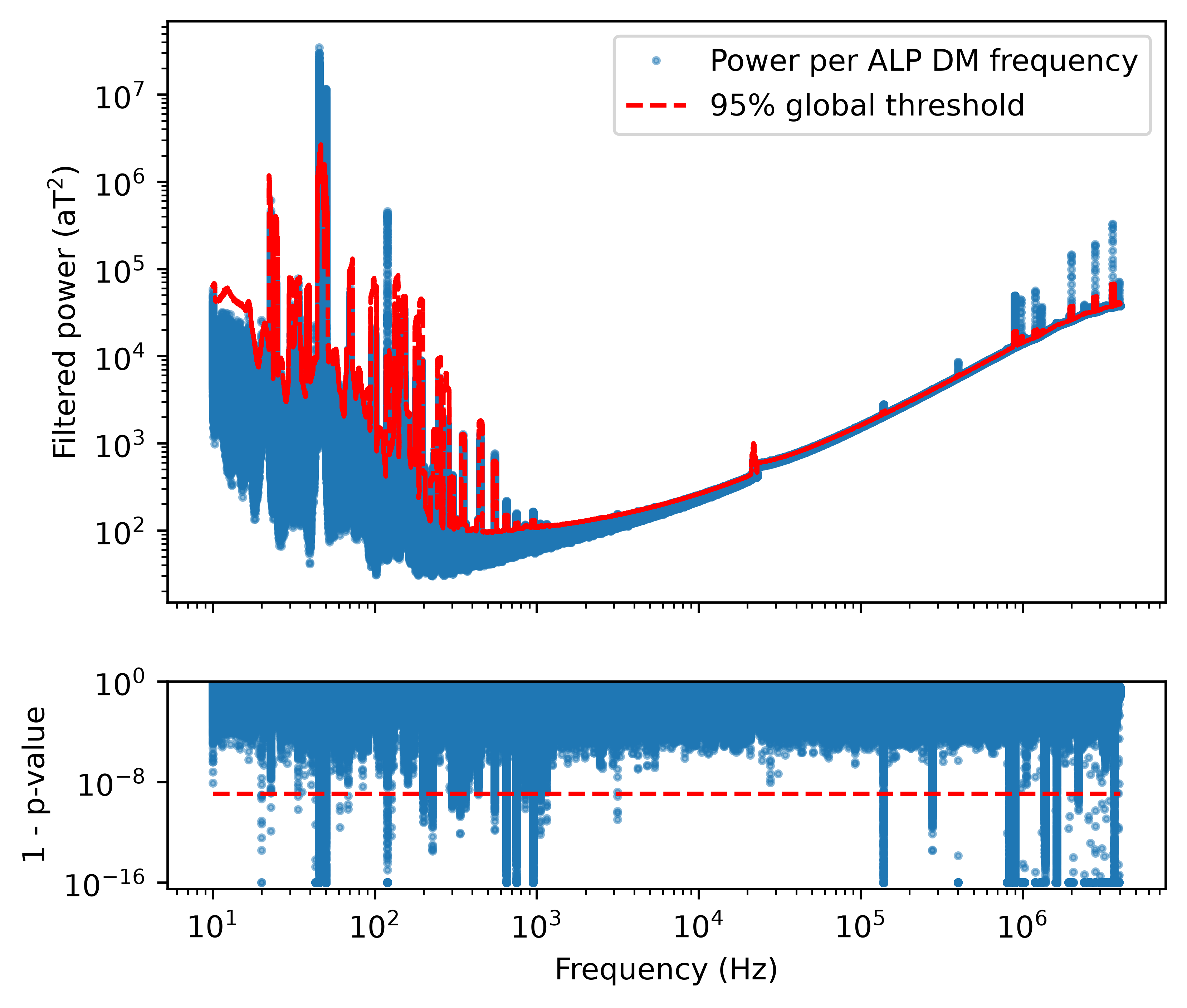}
	\caption{Combined power spectra of 11 days of data after performing matched filtering. There are $10{,}098$ candidates above the $95\%$ global threshold based on the noise distribution in each local frequency interval. After further tests, we find no ALP DM candidates in the data. Note that the linewidth of the ALP DM grows with frequency and that more frequency bins are combined in the higher frequencies, increasing the noise power per ALP DM frequency. The noise floor of the SQUID stays constant at high frequencies.}
	\label{fig:filtered_data}
\end{figure}

To determine whether an ALP DM signal is present in our data, we define a threshold based on the noise distribution. The matched filtered data are well represented by a gamma distribution, which is fully determined by its expected value and variance.
Because the noise level varies with frequency, we estimate the expected value and variance for the gamma distribution in a local frequency interval as shown in Appendices\,\ref{ASSS:distributions} and \ref{ASSS:data_distributions}. For each candidate $f_a$, we calculate the expected value and variance from the data corresponding to $2{,}500$ neighbouring ALP DM candidates on both sides of the candidate frequency at frequencies spaced by a fraction $10^{-5}$ of this frequency. This window is wide enough to give a statistically precise estimate, yet narrow enough that the expected value and variance of the noise vary negligibly over this bandwidth, as explained in Appendix\,\ref{ASSS:data_distributions}.
We found $10{,}098$ candidates above the $95\%$ global threshold, shown in \cref{fig:filtered_data}. To ensure that a candidate is not a noise artifact, we perform further tests. Firstly, we require no more than twelve consecutive ALP DM candidates, equivalent to less than $\sim1\%$ overlap between the lineshapes of the two edge frequencies, as this would be a feature broader than the ALP DM lineshape and not compatible with virialised ALP signatures. $1{,}551$ ALP DM candidates remain after this first test. Secondly, we check that the candidates are present in the $11$ independent datasets, and seven candidates remain. Thirdly, we compare the raw power of the remaining candidates bin by bin with the ALP DM lineshape. The spectral shape of these candidates is over an order of magnitude narrower than the expected ALP DM lineshape, as shown in Appendix\,\ref{ASSS:candidates}.
Thus, no candidates survive after performing these additional checks.
We proceed to set limits on electron-coupled ALP DM.

We apply a modified frequentist technique~\cite{Read2000Bounds,gavilan2025searching} to set bounds. It is described in detail in Appendix~\ref{ASS:exclusions}, and illustrated in \cref{fig:daily modulation timeseries CLS}d. Bounds based on confidence levels depend on the noise distribution and the noise-plus-signal distribution.
The expected value and variance of both distributions follow directly from our analysis. The combined noise-plus-ALP power is derived from an arbitrary noise amplitude distribution and an ALP DM amplitude distribution. Following the SHM, the latter is normal with mean zero.
Because each datafile has a different expected ALP DM power, we write the power in coupling strength units directly, where $\langle\mathcal{P}_{a}^{g\text{ae}}\rangle$ is the ALP DM power in units of coupling strength.
In particular,
\begin{align}
	\mathbb{E}\left(P_\textrm{n+a}\right) &= \mathbb{E}_\textrm{noise} + \langle\mathcal{P}_{a}^{g\textrm{ae}}\rangle\,,
    \label{eq:expected value n+a}
\end{align}
\begin{align}
	\mathbb{VAR}\left(P_\textrm{n+a}\right) &= \mathbb{VAR}_\textrm{noise} + \mathbb{E}_\textrm{noise}\langle\mathcal{P}_{a}^{g\textrm{ae}}\rangle \frac{2E}{B} + \langle\mathcal{P}_{a}^{g\textrm{ae}}\rangle^2 \Sigma\,,
    \label{eq:variance n+a}
\end{align}
where $B$, $E$, and $\Sigma$ are sums of different powers of the weights, defined in \cref{eq:BES_besquid,eq:B_besquid,eq:E_besquid,eq:S_besquid}. These $BE\Sigma$QUID variables depend on the ALP DM lineshape and the time of the day when the measurements are taken. Notably, the variance contains a cross term between the expected values of the noise distribution and the ALP DM distribution. 

\begin{figure}[ht]
	\centering
	\includegraphics[width=.48\linewidth]{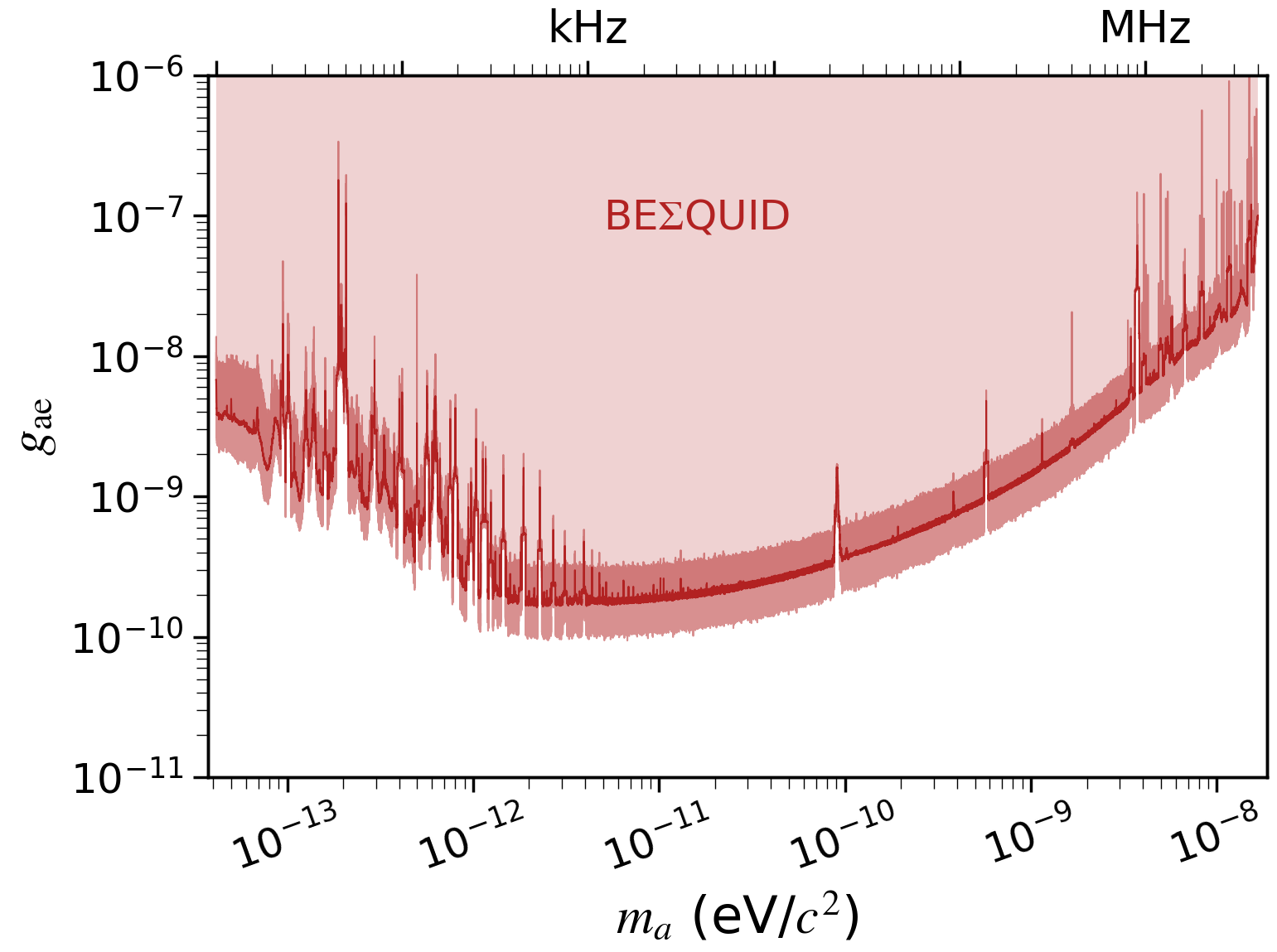}
	\includegraphics[width=.48\linewidth]{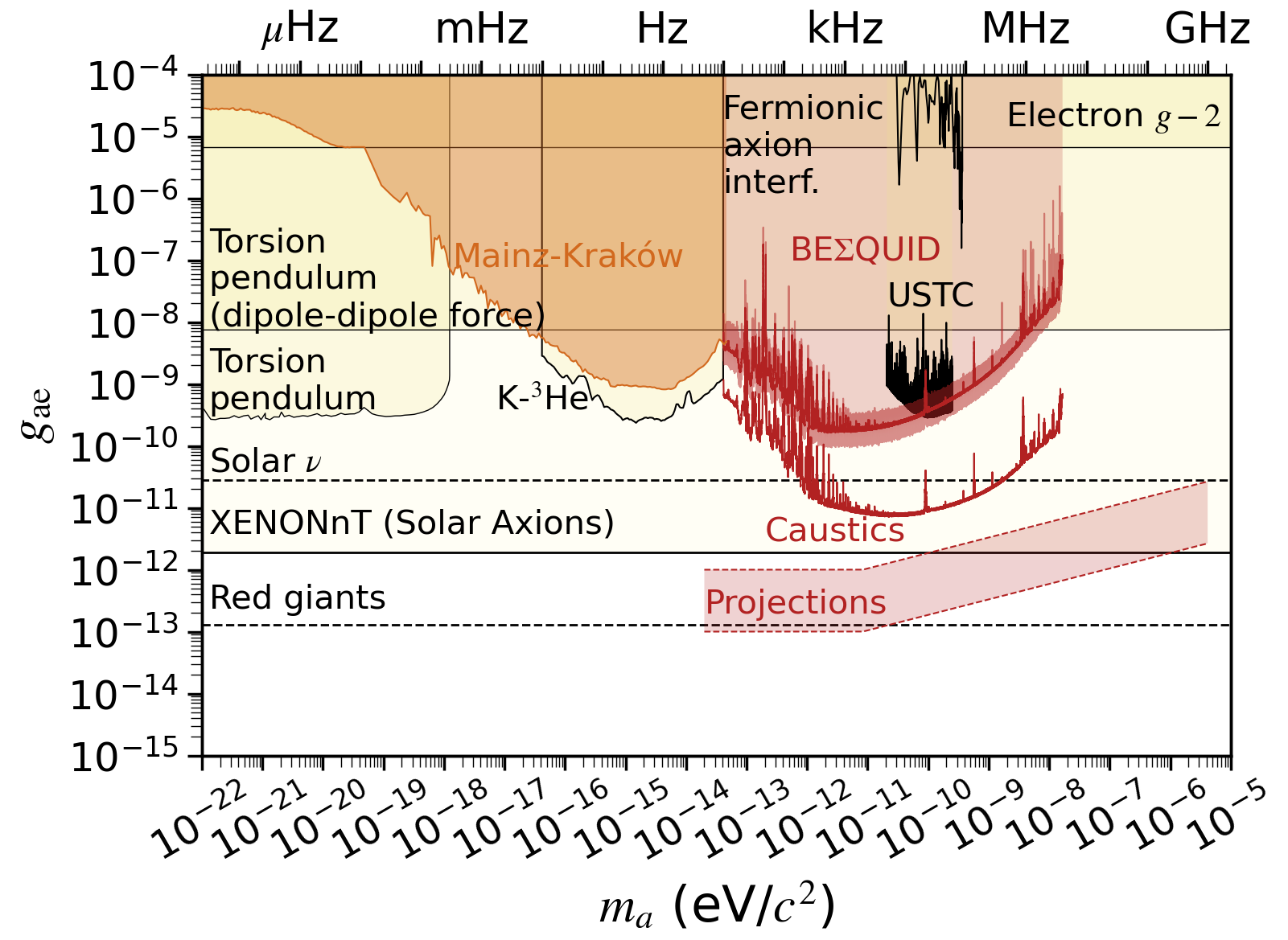}
	\caption{Left: 95\% confidence level exclusion on the electron coupling to ALPs $g_\text{ae}$ with mean limits (dark red). Right: $BE\Sigma$QUID exclusion compared to other limits. Laboratory (solid lines) and astrophysical (dashed lines) constraints are extracted from \cite{AxionLimits}: Electron $g-2$ \cite{Yan:2019dar}, torsion pendulum \cite{Terrano:2015sna, terrano2019constraints}, K-$^3$He \cite{lee2023laboratory}, Mainz-Krak\'ow \cite{gavilan2025searching}, Fermionic axion interferometer \cite{Crescini:2023zyl}, Superconductor magnetometers (USTC) \cite{Kang:2026fry}, XENONnT (Solar Axions) \cite{XENON:2022ltv}, Solar neutrinos \cite{Gondolo:2008dd}, and  red giant branch \cite{capozzi2020axion}.}
    \label{fig:exclusion}
\end{figure}

We find $\langle\mathcal{P}_{a}^{g\textrm{ae}}\rangle$ such that the noise-plus-ALP distribution is excluded with a $95\%$ confidence level. For this purpose, we assume gamma distributions for both power distributions, as justified in Appendices\,\ref{ASSS:distributions} and \ref{ASSS:data_distributions}.
The exclusion bounds are presented in \cref{fig:exclusion} (left), and compared to other bounds in \cref{fig:exclusion} (right). 
Note that setting limits and searching for candidate signals are independent analyses. Even if a real ALP DM signal were missed in the candidate search, the limits would remain valid: they are derived from the measured data, which would include that signal, and therefore exclude only coupling strengths that would produce a larger signal than observed.


\section*{Outlook, future work and vision}
In this work, we demonstrate a broadband search for electron-coupled ALP DM using a magnetic shield as a transducer and a SQUID-based magnetometer as the detector.
We search over the frequency range from $10\, \mathrm{Hz}$ to $4\, \mathrm{MHz}$ and obtain constraints on the ALP-electron coupling, up to 2 orders of magnitude improvement over current experimental limits \cite{Yan:2019dar,Terrano:2015sna}.
Combined with our Mainz-Krak\'ow spin interferometer \cite{gavilan2025searching}, electron-coupled ALPs are constrained in the range $m_a\approx \{10^{-22}-10^{-8}\}$\,eV.
Given the vast unconstrained parameter space of hypothetical constituents of DM, broadband experiments spanning several orders of magnitude in mass are highly motivated. The approach demonstrated here offers several directions for future improvement.

The accessible mass range can be extended towards higher frequencies. For the mu-metal shield used here, eddy currents confine the response to a thin skin layer and reduce the transduction to $|\mc{T}|\approx0.1$ at 1\,MHz (Appendix~\ref{AS:transduction}). In low-conductivity materials such as ferrites, eddy currents are negligible, and the transduction is limited only by the frequency dependence of the permeability. This would improve the sensitivity for higher frequencies, and allow to extend the search towards the GHz regime.

The sensitivity of the detector can be improved also. A flux concentrator could enhance the signal by more than an order of magnitude \cite{gao2025focusing}.
At the same time, the SQUID sensitivity could be improved in multiple ways.
The field noise scales with the pick-up coil diameter as $d^{-3/2}$. This field noise could be reduced by more than an order of magnitude by increasing the diameter $\approx 5$ times \cite{storm2017ultra}. 
Secondly, cooling the SQUID from 4.2\,K to 100\,mK would gain up to a factor of $\sqrt{42} \approx 6$, due to the square-root dependence of the field noise with temperature when limited by thermal fluctuations. Combined, an improvement in sensitivity to the coupling strength $g_\text{ae}$ of $\approx 10^2-10^3$ could be achieved in the near future. These projections of sensitivity to $g_\text{ae}$ are shown in \cref{fig:exclusion}, and would reach the most stringent astrophysical limits, and venture into unconstrained parameter space. The projections scale with the fourth-root of the frequency above the peak sensitivity frequency, and flat below.

A natural extension of this approach is to go beyond the standard halo model by accounting for non-Maxwellian distributed DM such as streams, caustics, clusters and sub-Galactic halos \cite{ADMX:2006kgb,ADMX:2024pxg,Sikivie:1997ng,OHare:2023rtm,Duffy:2008dk,Wilson:2025lhq}. These structures can produce enhanced or narrower spectral features and may therefore provide additional discovery opportunities.
In particular for caustics, assuming the current sensitivity, a reanalysis of this data could search below $g_\text{ae}= 10^{-11}$, as shown in \cref{fig:exclusion} (right). The enhancement is given by the reduced ALP velocity dispersion of $\approx100$\,m/s, and enhanced local DM density $\rho_\text{DM}=10$\,GeV/cm$^3$, which increases the coherence time and the amplitude of the ALP signal, respectively. One could also search for ALPs that are not necessarily DM, such as those produced around black holes in our Galaxy through superradiance \cite{Gavilan-Martin:2026zzw}.

Finally, ALPs and other DM candidates could produce different signatures inside MSRs due to the boundary conditions, generating a non-zero curl of the magnetic field inside the room. The SQUID (or any other magnetic field sensor) would pick up a magnetic signal. This includes dark photons and ALPs \cite{Barir:2026awl,Jiang:2023jhl}, as well as millicharged DM \cite{Arza:2025cou,Kryemadhi:2026}. These developments could establish shielded SQUID systems as a tool to explore a broad class of light dark-matter candidates.

\section*{Acknowledgments}
This work has been supported by the Cluster of Excellence ``Precision Physics, Fundamental Interactions, and Structure of Matter'' (PRISMA++ EXC 2118/2) funded by the German Research Foundation (DFG) within the German Excellence Strategy (Project ID 390831469) and ASPIRE (No. JPMJAP24C1) funded by JST.
EDH was supported by the MEXT World Premier International Research Center Initiative (WPI).
DFJK was supported by the U.S. National Science Foundation under grant PHYS-2510625. The work of YK was supported by the Alexander von Humboldt Foundation. RK acknowledges support by the German Research Foundation (DFG) within the project ``SPIKE MEG'' (No. 511192033). The authors thank Grzegorz Łukasiewicz and Oleg Tretiak.
LLM artificial intelligence agents were used to assist the editing of parts of this manuscript and the development of the model of the transduction of the pseudomagnetic field by the conducting magnetic shield (Appendix~\ref{AS:transduction}), but all other developed analyses, all scientific results, concepts and claims represent original work by the authors listed.

\section*{Author contribution statement}
RK built and maintains the experimental setup and performed the measurements.
EDH, DGM, ED, YK and AW developed the stochastic ALP model.
DFJK, DGM, DB and AW developed the model of ALP field transduction.
EDH, DGM, NM and AW conceptualised the experimental idea.
All authors contributed to the writing of the manuscript.

\section*{Competing interests statement}
The authors declare that they have no competing interests.

\section*{Methods}
\label{sec:methods}

\subsection*{Transduction of the Galactic electron-spin-coupled ALP background into a real magnetic field with a mu-metal shield}

A central question to be answered in order to interpret our experimental data is the following: if the ALP gradient field acts directly on the electron spins in the mu-metal, what real magnetic field would appear at the location of the SQUID,
and how does that field depend on frequency? 
The answer is encapsulated in the transfer function $\mc{T}(\omega)$ of Eq.~\eqref{eq:transfer-function-definition}.
Two crucial aspects simplify the task of estimating the transduction: (1) for the frequencies studied in this work, the ALP field is spatially uniform over the whole volume of the MSR, and (2) the shield can be assumed to respond linearly and without threshold to the weak pseudomagnetic field generated by the ALP field.

Over the search range, from $10$\,Hz to 4\,MHz, the ALP field is coherent over distances much larger than the MSR. At $\omega_a=2\pi\times 4$\,MHz the Compton wavelength is $\lambda_a\approx 75$\,m, and the coherence length is larger by $v_a^{-1}\sim10^3$, i.e., $\sim75$\,km for a virialised halo. Across a room dimension $L\approx2.5$\,m the phase of $\bs{B}_a$ therefore varies by at most $\Delta\phi\sim2\pi L/(v_a^{-1}\lambda_a)\lesssim 10^{-4}$, and less at lower frequencies. We therefore treat $\bs{B}_a$ as a spatially uniform oscillating drive acting simultaneously on the entire shield. Any spatial structure or phase lag of the induced real field then arises from the electrodynamic response of the shield, not from the ALP field.

Earlier work debated whether a pseudomagnetic field must exceed a minimum amplitude before a ferromagnetic shield responds~\cite{vorobyov1988new,bobrakov1991experimental,ritter1990experimental,pan1992experimental,chui1993experimental}. Reference~\cite{jackson2016magnetic} resolved this by considering how the magnetisation of a soft ferromagnet changes. For small field excursions, domain walls bulge between pinning points and the magnetisation within domains rotates by small angles; both processes are continuous and reversible. Irreversible processes, such as Barkhausen jumps, become important only at larger amplitudes. Near zero field the magnetisation follows the Rayleigh law~\cite{chikazumi1997physics},
\begin{align}
\bs{M}\approx\prn{\chi_0+\frac{\eta_R}{2}\left|\bs{H}\right|}\bs{H},
\label{eq:Rayleigh}
\end{align}
where $\chi_0$ is the initial susceptibility and $\eta_R$ the Rayleigh constant. For sufficiently small $|\bs{H}|$ the linear term dominates, and the response is reversible and field independent~\cite{gohil2019mitigation}. Consistent with this, the shielding factor of an innermost mu-metal layer was found to be constant for applied fields between $10^{-10}$\,T and $10^{-7}$\,T~\cite{jackson2016magnetic}, a range that includes the fields acting on the innermost layer of the PTB ZUSE MSR, where the residual field after degaussing is below 1.5\,nT~\cite{Voigt2013}. The shield therefore responds to the ALP gradient through a differential susceptibility about its operating point, with no threshold. 

\subsubsection*{Quasistatic transfer function}

If the magnetisation of the shield is carried by electron spins, they respond to the ALP pseudomagnetic field $\bs{B}_a$ exactly as to a real field. At the quasistatic limit, this leads to an exact mapping between the two problems (see Appendix~\ref{AS:transduction}): the real field inside the shield that is produced by the pseudomagnetic field is the same as that which would be generated by a real applied magnetic field. Inside the MSR, the real field generated by the electron-spin response of the soft ferromagnetic shield attempts to compensate the effect of the pseudomagnetic field.
The transduction factor is then
\begin{align}
\mc{T}=-\left(1-\frac{1}{S}\right)\,,
\label{eq:T-from-S}
\end{align}
where $S$ is the shielding factor.

Modelling the shield as a thin spherical shell of radius $R$ and wall thickness $d$, 
\begin{equation}
S\simeq1+\tfrac23\mu d/R\,,
\label{eq:shieldingfactor}
\end{equation}
with $\mu$ the permeability of the mu-metal. This expression is derived in \cref{eq:Sstatic,eq:Sstaticderivation1,eq:Sstaticderivation2}. 
For our experiment, this gives $S\approx73$ for the innermost layer, which gives $\mc{T}\approx-0.986$.
If the microscopic origin of the shield magnetisation was due to electron orbital angular momentum rather than intrinsic spin, $|\mc{T}|$ would be reduced by the corresponding fraction.

\subsubsection*{Frequency dependence of the transfer function}
\label{sec:model transfer function}

At non-zero frequency, \cref{eq:T-from-S,eq:shieldingfactor} no longer hold. A real oscillating field is accompanied by an induced electric field that drives eddy currents in the wall, whereas the pseudomagnetic field is not. We therefore include in our modelling a non-zero conductivity $\sigma$ of the mu-metal. For the material parameters we use the values of Ref.~\cite{storm2017ultra}, $\sigma=1.5\times10^6$\,S/m and $\mu\approx45000+1800i$ (magnetic loss tangent $\mu''/\mu'\approx0.04$). These were obtained by reproducing the measured wall noise between $\approx20$\,Hz and 20\,kHz with a model of a closed, conducting mu-metal cube in an MSR at PTB similar to the one used in this experiment, with materials from the same manufacturer.

The relevant length scale is the frequency-dependent skin depth, $\delta_s=\sqrt{2/(\omega\mu_0\mu\sigma)}$, which is 0.6\,mm at 10\,Hz for these parameters, where $\mu_0$ is the permeability of free space. 
The pseudomagnetic field itself is not screened and drives the spins throughout the wall. The real flux produced by the resulting magnetisation, however, induces eddy currents that confine it to skin layers, and only the inner skin layer experiences no screening. Once $\delta_s\ll d$, the transfer function therefore becomes independent of the wall thickness,
\begin{align}
\mc{T}\simeq-\frac{\Lambda}{1+\Lambda},\qquad \Lambda=(1+i)\frac{\mu\delta_s}{R},
\label{eq:T-hf-methods}
\end{align}
with $\mu\delta_s$ taking the role that $\mu d$ plays in the quasistatic limit. According to this model, the magnitude of the transduction remains close to unity while $|\mu\delta_s|\gg R$ and falls as $\omega^{-1/2}$, above a few kHz for the PTB ZUSE MSR.

\begin{figure}[htb]
\centering
\includegraphics[width=0.6\linewidth]{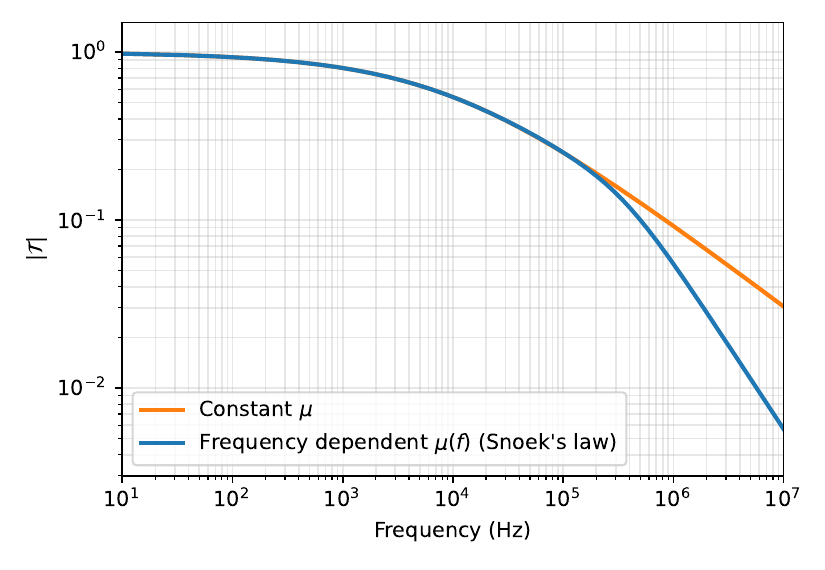}
\caption{\label{fig:T}Magnitude of the transfer function $|\mc{T}|$ as a function of frequency for a constant permeability $\mu$ (orange) and for $\mu$ that decreases after reaching a resonance frequency given by Snoek's law (blue). The shield is treated as a closed spherical mu-metal shell of radius $R=1.25$\,m and wall thickness $d=3$\,mm, with $\mu=45000+1800i$ and $\sigma=1.5\times10^6$\,S/m. The model includes the eddy currents generated in the wall. For constant $\mu$, the transduction is close to unity at low frequencies and decreases as $\omega^{-1/2}$ above a few kHz, as the response becomes confined to the inner skin layer of the wall. A frequency dependent permeability reduces the transduction by an additional factor $\approx 3$ at 4\,MHz.}
\end{figure}

Note that so far we have assumed that the ``intrinsic'' permeability is constant over the whole frequency range. There are caveats to this assumption. 
In a mu-metal shield, magnetic domains realign to an external field, which causes a magnetisation that reduces the external field inside the shield.
In particular, one can estimate the resonance frequency $f_r$ of the domains using Snoek's law \cite{snoek1948dispersion,acher2008generalization} for bulk ferromagnets, $(\mu-1)\,f_r=\frac{2}{3}\,\frac{\gamma}{2\pi}\mu_0M_s$, where $M_s$ is the saturation polarisation and $\gamma/(2\pi)\approx28$\,GHz/T is the gyromagnetic ratio of the electron.

For the permeability of the MSR and assuming a saturation magnetisation of 0.8\,T \cite{matthey_mumetall}, the resonance frequency is approximately $\approx300$\,kHz. Assuming that the permeability falls as a function of frequency as $\mu(f)=1+(\mu-1)/(1-if/f_r)$, where we use $f_r$ as the characteristic frequency scale, our model gives a transfer function that decreases faster than for constant permeability above the resonance frequency, smaller by a factor of $\approx3$ at 4\,MHz. 

Figure~\ref{fig:T} shows $|\mc{T}(\omega)|$ as a function of frequency for constant permeability, and for a permeability that decreases above the resonance frequency. 
For the exclusion bounds we use the latter, which gives the smaller transduction and the more conservative limits.

The transfer function also acquires a phase lag, $\arg(-\mc{T})$. For constant permeability it increases from $\approx1^\circ$ at 10\,Hz to $45^\circ$ at high frequency; for the permeability that decreases above the resonant frequency it reaches $\approx86^\circ$ at 4\,MHz, approaching $90^\circ$.
Because $\bs{B}_a$ is uniform over the room, this lag is common to the whole room and does not affect our search. For the vertical field at the centre of the room, $\bs{B}\ts{SQUID}$ and $\bs{B}_a$ are collinear by symmetry.

\subsection*{Superconducting quantum interference device magnetometer and magnetic shield}

The dark matter search deploys an ultra-sensitive multi-channel SQUID system which is operated in the MSR and described in detail in Ref.\,\cite{Barnes2026}. The current-sensing SQUIDs are housed in individual superconducting shields and are coupled inductively to unshielded magnetometer pick-up coils.

\begin{figure}
    \centering
    \includegraphics[width=0.6\linewidth]{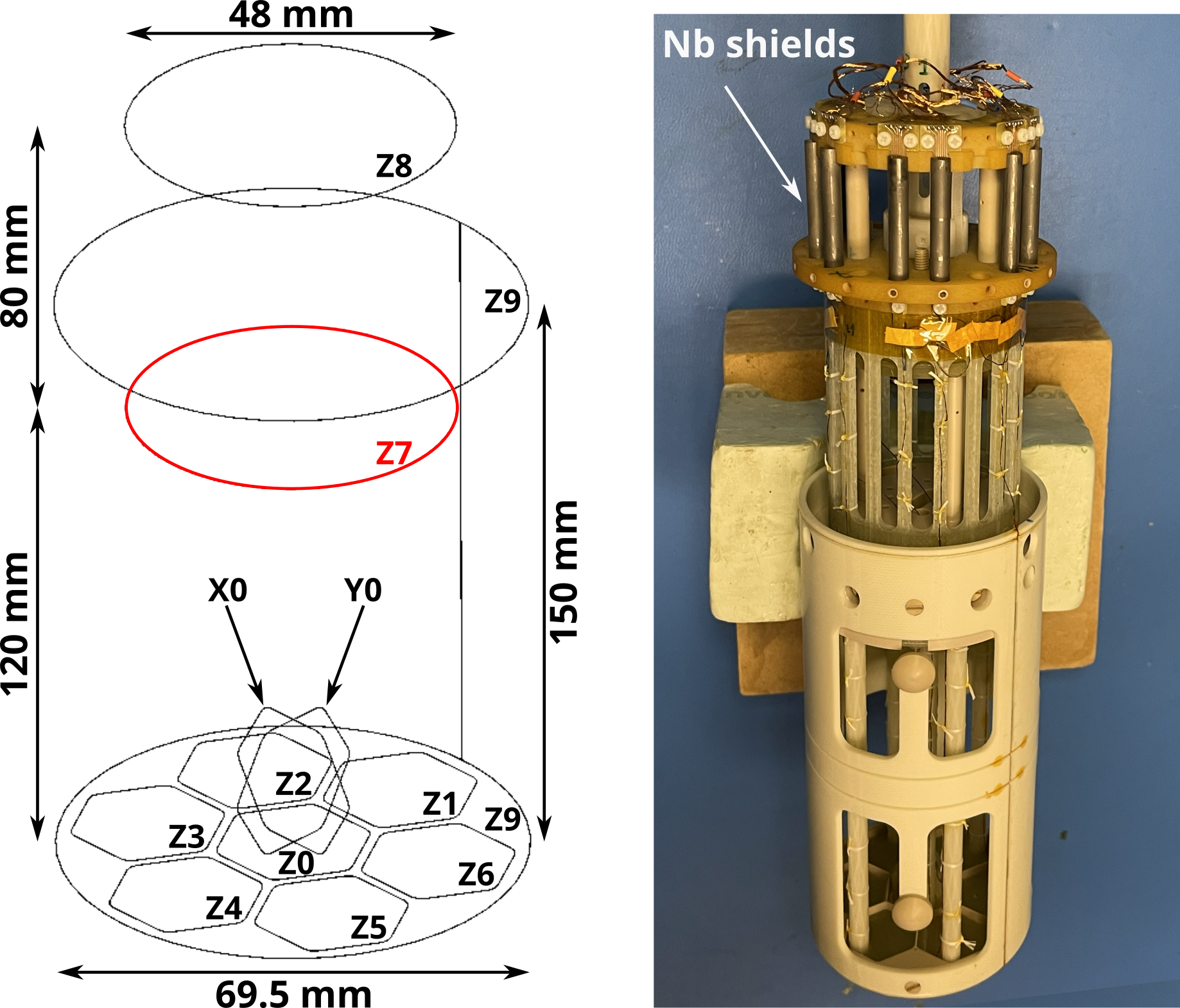}
    \caption{Left: Layout of the SQUID system showing all 12 pick-up coils. The deployed magnetometer Z7 is highlighted in red. Right: Picture of the assembled sensor probe showing some of the superconducting niobium shields (adapted from~\cite{Barnes2026}).}
    \label{fig:SQUID_system_cropped}
\end{figure}

The layout of the sensor pick-up coils and a picture of the assembled probe head are shown in \cref{fig:SQUID_system_cropped}. Each pick-up coil is connected via a detachable superconducting contact to the input coil of its own dedicated SQUID current sensor, part of the PTB-C7 sensor family. The SQUID readout is performed electronically (XXF-1 Electronics, Magnicon GbR) and feedback into the input circuit (as opposed to the SQUID) is implemented to avoid cross-talk between channels \cite{Brake1986}.  For the search we use the magnetometer Z7 which has a diameter of 48~mm and is sensitive in the $z$-direction. Magnetometer Z8 and gradiometer Z9 are also operated (but not acquired) avoiding shielding currents in their fully superconducting input circuits which would lead to parasitic signal distortions in Z7 due to non-negligible mutual inductances \cite{Koerber2023}. The hexagonal bottom magnetometers are not operated, as the mutual inductance can be neglected due to distance or geometry. The SQUID system is housed in a low noise liquid helium dewar (Cryoton, LH 16.4 NTE) which was upgraded analogous to the procedure described by Ref.\,\cite{storm2017ultra}, resulting in negligible intrinsic dewar noise. 

The measurements were performed by centrally positioning the magnetometer Z7 in the ZUSE MSR of PTB \cite{Voigt2013}. Figure \ref{fig:BESQUID Schematic} (c) shows schematically the geometry of the MSR together with the SQUID system. The MSR consists of two layers of high permeability mu-metal and a high conductivity layer of copper plated aluminium between them. A cross section of the wall is shown in Figure \ref{fig:BESQUID Schematic} (a) The mu-metal layers are 3~mm thick and assembled from panels made of 4 layers of 0.75~mm thick individual mu-metal strips. The volume enclosed by the inner mu-metal layer is (2.56 $\times$ 2.56 $\times$ 2.38)~m$^3$. The measured shielding factor amounts to $\gtrsim$100 at a frequency of 0.1~Hz. As the PTB-site is prone to significant low frequency interference by the nearby Berlin underground, an active shielding system around the MSR is installed which reduces the disturbances approximately by a factor of 2.5 (3.85~nT to 1.49~nT, peak-to-peak values)~\cite{Barnes2026}.

\subsection*{Data Collection}
The continuous 390 minutes, 50~kHz sampling rate data stream was acquired with a DAQ card NI 4462 and an input range of $\pm$10~V without high-pass filtering (DC coupling). An example of the data is shown in \cref{fig:daily modulation timeseries CLS}b where the reduced disturbances due to the Berlin underground service break are visible. The quasi-continuous 10~MHz sampled data stream was recorded with a DAQ card NI 5922 with an input range of $\pm$1~V and an intrinsic high-pass filter of 90~Hz (AC coupling). The 1~minute long data streams were saved with an average delay of 0.5~seconds between the individual 390 files. The parameters of the SQUID magnetometer Z7 and the DAQs were chosen such that the equivalent SQUID voltage noise $S_V^{1/2}$ was at least 10 times larger than the intrinsic DAQ noise.
The white noise background of the SQUID-magnetometer in the MSR amounts to $\sim$105\,aT/Hz$^{1/2}$. The noise increases below $\sim$20 kHz due to Johnson noise in the mu-metal. Below $\sim$100~Hz the noise starts to be dominated by external noise which is insufficiently attenuated by the MSR. 
The SQUID was calibrated by driving  a small test field from 10 kHz to 4 MHz. The frequency response is flat with a roll-off starting at around 1\,MHz, which is consistent with the measured noise spectrum. At 4\,MHz the response is reduced by $\approx 20\%$.

\subsection*{Data analysis and exclusion bounds -- summary}
\label{MSS:data analysis}
This section summarises the data analysis and the procedure used to set exclusion bounds. The derivations of the stochastic signals are given in Appendix~\ref{ASS:model}, the exclusion procedure in Appendix~\ref{ASS:exclusions}, and the implementation in Appendix~\ref{ASS:implementation}.

The analysis converts measured magnetic power into ALP-electron coupling strength. 
Depending on the time of each of the $N$ measurements $j$, the projected ALP velocity distribution changes. The relationship between ALP power and coupling strength is different for each measurement (file). To take that into account, we convert ALP power into coupling strength units with a measurement-dependent conversion factor $\alpha_j$,
\begin{align}
	\langle\mathcal{P}_a\rangle_j = \frac{g_\text{ae}^2}{\alpha_j^2}
	\equiv \frac{\langle\mathcal{P}_{a}^{g_\text{ae}}\rangle}{\alpha_j^2}\,,
	\label{eq:conversion_P_gae_main}
\end{align}
The quantity $\langle\mathcal{P}_{a}^{g_\text{ae}}\rangle = g_\text{ae}^2$ is the ALP power expressed in coupling strength units.
To combine frequency bins and files, we compute the power spectrum of each file (example in \cref{fig:daily modulation timeseries CLS}c). We denote by $P_{ij}$ the magnetic power in frequency bin $i$ of measurement $j$. For each candidate ALP frequency $f_a$, the $M$ bins covered by the ALP line in all $N$ measurements are combined into a single power in coupling units, 
\begin{align}
	P(f_a) = \sum_{i}^{M}\sum_{j}^{N} A_{ij}P_{ij},
	\qquad
	A_{ij} = \alpha_j^2\,\beta_j\,\lambda_{ij}\,\kappa_j .
	\label{eq:combined_power_main}
\end{align}
The combined weights $A_{ij}$ result from the following requirements. The ALP power is spread over adjacent frequency bins according to the ALP lineshape for measurements longer than the coherence time. 
The total number of frequency bins in the ALP lineshape $M$ increases with frequency $f_a$.
The lineshape depends on the laboratory velocity relative to the dark-matter halo and on its angle to the sensitive axis.
The parameters $\lambda_{ij}$ weight each bin according to the expected ALP power in each frequency bin, and change with the Earth's motion.
The factor $\beta_j=1/\sum_i^M\lambda_{ij}^2$ ensures power conservation such that the filtered power can be converted with \cref{eq:conversion_P_gae_main} to coupling strength units: each measurement is converted to coupling units with $\alpha_j^2$. Finally, we combine the measurement files by a weighted average. The weight $\kappa_j$ is proportional to the inverse of the variance of the individual data file $j$, which for measurements with comparable magnetic noise are $\kappa_j\propto\alpha_j^{-4}\propto\langle v_j^2\rangle^2$, normalised to $\sum_j\kappa_j=1$.

Because both the noise and the ALP field are stochastic, the combined power $P(f_a)$ is a random variable, and its statistics determine the bounds. In the absence of an ALP, its mean $\mathbb{E}_\text{noise}$ and variance $\mathbb{VAR}_\text{noise}$ are estimated from the data at neighbouring frequencies, excluding the candidate itself. In the presence of an ALP, the expected value and variance become Eqs.~\eqref{eq:expected value n+a} and \eqref{eq:variance n+a},
with the $BE\Sigma$QUID parameters
\begin{align}
	B = \sum_{j}^{N}\alpha_j^2\beta_j\kappa_j,\qquad
	E = \sum_{j}^{N}\alpha_j^2\beta_j^2\kappa_j^2\sum_{i}^{M}\lambda_{ij}^3,\qquad
	\Sigma = \sum_{j}^{N}\beta_j^2\kappa_j^2\sum_{i}^{M}\lambda_{ij}^4.
	\label{eq:BES_besquid}
\end{align}
The expected value and variance uniquely define a Gamma distribution, which we use to approximate the probability distributions of both the noise alone and the noise with an ALP signal. 

We set exclusion bounds using the CL$_\text{s}$ method~\cite{Read2000Bounds,gavilan2025searching} (\cref{fig:daily modulation timeseries CLS}d). For the measured power $P(f_a)$ at a given ALP frequency $f_a$, we compute the cumulative probability of observing a power at or below $P(f_a)$ under the noise-only hypothesis, $C_\text{noise}$, and under the noise-plus-ALP hypothesis, $C_\text{n+a}(g_\text{ae})$. The confidence level is
\begin{align}
	CL = 1-\frac{C_\text{n+a}}{C_\text{noise}},
\end{align}
and the bound is the smallest $g_\text{ae}$ for which $CL\geq0.95$. Normalising by $C_\text{noise}$ prevents a downward noise fluctuation from excluding couplings to which the experiment is not sensitive. The resulting limits are therefore conservative: their true coverage is at least 95\%.

\begin{figure*}[ht]
	\includegraphics{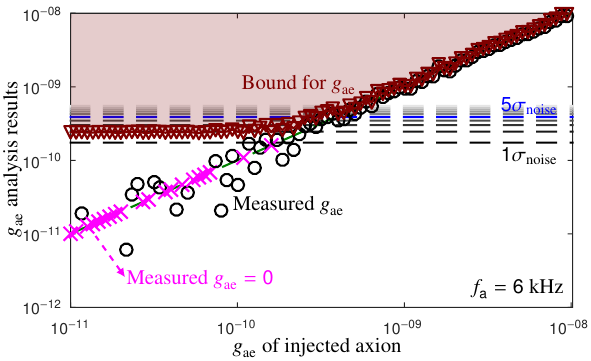}
	\caption{\label{fig:analysis}Validation of the analysis by signal injection at $f_a=6$\,kHz. Recovered coupling $\hat g_\text{ae}$ versus injected $g_\text{ae}$ (black circles; magenta crosses where $\hat g_\text{ae}=0$). The resulting bound (red down-pointing triangles) levels off at lower values. Green dashed line: $\hat g_\text{ae}=g_\text{ae}$. Horizontal dashed lines: coupling equivalent to 1--10 standard deviations of the noise ($5\sigma$ in blue).}
\end{figure*}

We validate the analysis by signal injection. Simulated ALP signals with known $g_\text{ae}$ are injected into one low-frequency data file, and that file is analysed alone (Fig.~\ref{fig:analysis}). As a point estimate of the coupling, we use the excess power above the noise mean, $\hat g_\text{ae}^2=\max(0,P_\text{meas}-\mathbb{E}_\text{noise})$. It is set to zero when the measured power falls below the noise mean, since $g_\text{ae}^2$ cannot be negative. For injected signals well above the noise, $\hat g_\text{ae}$ recovers the injected value. Below about one noise standard deviation, the estimate is dominated by the particular noise realisation. At the frequency shown, the noise happens to fluctuate low, so the estimate continues to track the injected value. Where the noise fluctuates high, the estimate would instead level off at the noise excess. This dependence on the measured value is exactly what the CLs construction accounts for.

\bibliography{References}

\clearpage

\appendix

\section{Analysis}
\label{AS:analysis}

The axion-like particle (ALP) signal is intrinsically stochastic. With reasonable assumptions however, it is possible to derive the average lineshape of the signal. In the so-called isothermal model, one core assumption is, that the ALP signal is due to a large number of individual, mostly non-interacting particles of mass $m_a$ \cite{foster2018revealing} to make up the local dark matter density $\rho_\text{DM}$. These particles follow a velocity distribution given by a Maxwell-Boltzmann distribution with parameters matching that of luminous matter. There are also other models, for example when bosonic dark matter has no time to virialise and instead forms caustics in phase-space resulting in a different velocity distribution of the local dark matter density. In any case however, dark matter behaves like a cloud of particles in the gravitational potential of the galaxy.
To calculate the total signal in a detector on Earth, each particle can be treated as a plane wave and added together. Since the particles are independent, their phases are uncorrelated and can be treated as a random number drawn from a uniform distribution in $\left[0, 2\pi\right)$. 
The averaged lineshape of the gradient is slightly different from the lineshape of the field itself, with a dependence on the probed direction~\cite{gramolin2022spectral, lisanti2021stochastic}.

The emphasis here is on average lineshape. For a given individual time series measurement of a given duration, the Fourier transform of the ALP signal features random magnitudes and phases in each observed frequency bin given its underlying distribution. If repeated measurements are performed with starting times separated by more than the characteristic coherence time, these amplitudes and phases can be considered independent and are therefore generally different samplings from the same distribution. The associated probability density functions can be computed considering these assumptions.

In the following, we first mathematically describe the model and how it can be analysed to search for ALPs. Next, we describe how to set limits including implications based on the model. Finally, we explain the implementation details for measured data.

\subsection{Model}
\label{ASS:model}

\subsubsection{ALP field model}

Below we use standard units instead of natural units, since the conversion between the measured magnetic field and the exclusion bound for the coupling constant is rather important.
The conversion factor is defined here, and it can be compared to Eq.~\eqref{eq:conversion} from the main text, which was derived using natural units.

For ultra-low masses, as for the ALP investigated here, locally on the laboratory scale it behaves as an oscillating, classical, field $a$. This field can be modelled as a superposition of $N_\text{ALP}$ independent oscillators~\cite{foster2018revealing}
\begin{align}
	a\prn{\bs{r},t} = \frac{a_0}{\sqrt{N_\text{ALP}}} \sum_n^{N_\text{ALP}} \sin(2\pi f_n t - \bs{k}_n\cdot\bs{r} + \phi_n),
	\label{eq:ALP field}
\end{align}
where $\bs{r}$ is the laboratory location, $t$ is time, $a_0$ is the ALP field amplitude, while $f_n$, $\bs{k}_n$ and $\phi_n \in \left[0,2\pi \right)$ are the frequency, wave vector and phase of oscillation $n$ respectively. The amplitude relates to the local dark matter energy density $\rho_\text{DM}$ as
\begin{align}
	a_0 = \frac{\hbar \sqrt{2\rho_\text{DM}}}{m_a c}
	\label{eq:a0}
\end{align}
with $\hbar$ the reduced Planck's constant, $m_a$ the ALP mass and $c$ the speed of light. This density is about $\rho_\text{DM}\approx0.4$~GeV/cm$^3\approx64$~\textmu J/m$^3$. Considering relativistic corrections to the mass for a relative velocity $v_n$, the frequency of an ALP is given by
\begin{align}
	f_n = \left(1+\frac{v_n^2}{2c^2}\right)f_a.
	\label{eq:fn}
\end{align}
Here, $f_a$ is the ALP Compton frequency ($f_a=m_a c^2/h$), and $v_n$ is the magnitude of the velocity relative to the laboratory. Assuming the standard halo model for our laboratory's galaxy~\cite{schumann2019direct,evans2019refinement}, the velocity vector $\bs{v}_n$ follows a Gaussian distribution with zero mean for each spatial direction in the galactic rest frame
\begin{align}
	\mathbb{PDF}\left(v_i\right)dv_i = \frac{1}{\sqrt{2\pi\sigma_v^2}} e^{-\frac{v_i^2}{2\sigma_v^2}}dv_i
	\label{eq:distribution}
\end{align}
with $v_i$ the velocity in direction $x$, $y$ or $z$, and the standard deviation $\sigma_v=v_0/\sqrt{2}$. $v_0$ is the circular rotation speed of the laboratory's galaxy at its solar radius.
Finally, the wave vector is
\begin{align}
	\bs{k}_n=m_a\bs{v}_n/\hbar.
	\label{eq:kn}
\end{align}

\subsubsection{Conversion of pseudo magnetic field to coupling constant}

The interaction Lagrangian, as shown in the main text in Eq.~\eqref{eq:Lae}, is
\begin{align}
	\mc{L}_\text{ae} = \frac{\hbar}{c} \frac{\sqrt{\hbar c}g_\text{ae}}{2m_e} \left(\partial_\mu a\prn{\bs{r},t}\right)\,\bar{\psi}_e \gamma^\mu \gamma_5 \psi_e,
\end{align}
where $g_\text{ae}$ is the ALP-electron coupling constant, $m_e$ the electron mass, $\gamma^\mu$ and $\gamma_5$ are Dirac matrices and $\psi_e$ the electron Dirac field~\cite{ParticleDataGroup:2024v6,redondo2013solar,berlin2024physical}. This leads to the Hamiltonian
\begin{align}
	\mc{H}_\text{ae} = -\frac{1}{c} \frac{\sqrt{\hbar c}g_\text{ae}}{m_e} \left(\bs{\nabla} a\prn{\bs{r},t}\right) \cdot \bs{S}
\end{align}
with $\bs{S}=\hbar\bs{\sigma}/2$. The Hamiltonian for a magnetic field is $\mc{H}_{b}=-\gamma_e \bs{B}\cdot\bs{S}$ with $\gamma_e$ the gyromagnetic ratio of the electron. Comparing the Hamiltonians, the ALP field can be described as a pseudo magnetic field $\bs{B}_a$ as
\begin{align}
	\bs{B}_a\prn{\bs{r},t}=\frac{1}{c} \frac{\sqrt{\hbar c}g_\text{ae}}{m_e\gamma_e} \bs{\nabla} a\prn{\bs{r},t}.
\end{align}
Inserting Eq.~\eqref{eq:ALP field}, this field is
\begin{align}
	\bs{B}_a\prn{\bs{r},t} = -\frac{1}{c}\frac{\sqrt{\hbar c}g_\text{ae}a_0}{m_e\gamma_e\sqrt{N_\text{ALP}}} \sum_n^{N_\text{ALP}} \bs{k}_n \cos(2\pi f_n t - \bs{k}_n\cdot\bs{r} + \phi_n).
\end{align}
Inserting Eqs.~\eqref{eq:a0}~and~\eqref{eq:kn} and choosing $\bs{r}=\bs{0}$ results in
\begin{align}
	\bs{B}_a\prn{\bs{r},t} = -\sqrt{\frac{\hbar}{c^3}} \frac{g_\text{ae}\sqrt{2\rho_\text{DM}}}{m_e\gamma_e\sqrt{N_\text{ALP}}} \sum_n^{N_\text{ALP}} \bs{v}_n \cos(2\pi f_n t + \phi_n).
	\label{eq:Bpseudo_final}
\end{align}
Since our detector is sensitive to a specific direction, we look at the field in a single direction, which we call $B_a$, and for this direction the velocity is $v$. \textit{Therefore, below, instead of working in three dimensions, we work in the direction of the sensitive axis of the detector.}

The measurement data are analysed in the frequency domain. Specifically, we look at the power for a given mass, thus frequency, of a potential ALP. Thus, we want to know the power of the ALP's pseudo magnetic field. For an oscillating signal, the average power is
\begin{align}
	\mathcal{P}\,[\text{T}^2] = \frac{1}{T_\text{period}}\int_{0}^{T_\text{period}} B^2 dt
	\label{eq:integrated_power_time}
\end{align}
with $T_\text{period}=1/f$ its period. Thus, ignoring the constant factor in front of the sum of Eq.~\eqref{eq:Bpseudo_final}, we get for the pseudo magnetic field the average power
\begin{align}
	\mathcal{P}_a\,[\text{T}^2] &\propto \sum_n^{N_\text{ALP}} \frac{1}{T_n}\int_{0}^{T_n} v^2_n \cos^2(2\pi f_n t + \phi_n) dt\nonumber\\
	&= \sum_n^{N_\text{ALP}} \frac{v^2_n}{2} \equiv \frac{N_\text{ALP}}{2} \langle v^2\rangle.
\end{align}
Here, $\langle v^2\rangle$ is the expected value of the square of the velocity. Note again that this is the average power in the direction of the sensitive axis only. Putting back the constant, and taking into account that we now are computing the expected average power, we get
\begin{align}
	\langle\mathcal{P}_a\rangle\,[\text{T}^2] = \frac{\hbar}{c^3} \frac{\rho_\text{DM}g^2_\text{ae}}{m_e^2\gamma_e^2} \langle v^2\rangle.
\end{align}
Given the measured power in pseudo magnetic field, we can convert to the coupling constant using a conversion factor $\alpha$ defined as
\begin{align}
	\alpha = -\sqrt{\frac{c^3}{\hbar}}\frac{m_e\gamma_e}{\sqrt{\rho_\text{DM}\langle v^2\rangle}}
	\label{eq:conversion_factor}
\end{align}
resulting in
\begin{align}
	\langle\mathcal{P}_a\rangle\,[\text{T}^2] = \frac{g_\text{ae}^2}{\alpha^2}.
	\label{eq:conversion_P_gae}
\end{align}
The pseudo magnetic field in a single direction can be written as
\begin{align}
	B_a = \sqrt{2}\frac{g_\text{ae}}{\alpha} \frac{1}{\sqrt{N_\text{ALP}}} \sum_n^{N_\text{ALP}} \frac{v_n}{\sqrt{\langle v^2\rangle}} \cos(2\pi f_n t + \phi_n),
	\label{eq:pseudomagneticfield}
\end{align}
where $\sqrt{2}$ is a factor stemming from computing the power instead of the amplitude. With an estimate of $\sqrt{\langle v^2\rangle}\approx v_0\approx 220$~km/s (from the main text), we get
\begin{align}
	\alpha \approx4.6\times 10^7~\text{T}^{-1}.
	\label{eq:conversion_factor_approximation}
\end{align}
Therefore, the conversion from $g_\text{ae}=10^{-13}$ to the expected amplitude of a pseudo magnetic field for $N_\text{ALP}=1$, when approximating $\frac{v_n}{\sqrt{\langle v^2\rangle}}\approx1$, is
\begin{align}
	B_a \equiv \sqrt{2}\frac{g_\text{ae}}{\alpha}\approx 3.1 \times 10^{-21}~\text{T}.
\end{align}
This is consistent with the conversion given in main text Eq.~\eqref{eq:conversion}. Note that the pseudo magnetic field and induced magnetic field, which is measured in our case, relate to each other as described in the Methods Section and Appendix~\ref{AS:transduction}.

\begin{figure*}[hb]
	\includegraphics{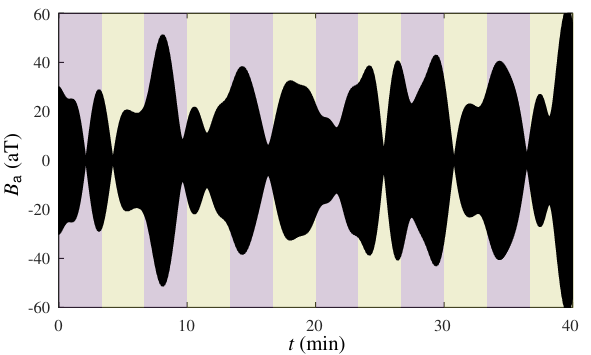}
	\caption{\label{AFigure:ALP_signal}Example of the pseudomagnetic field calculated for of an ALP with a frequency $f_a=6000$~Hz and a coupling constant $g_\text{ae}=7\times 10^{-10}$. The characteristic coherence time is about $2\times10^2$~s, indicated via shaded areas as guide-to-the-eye.}
\end{figure*}

In Fig.~\ref{AFigure:ALP_signal}, an example (numerically calculated) pseudo magnetic field given Eq.~\eqref{eq:pseudomagneticfield} is plotted. This showcases the characteristic coherence time of the ALP signal, which consists of a sum of coherent signals. This characteristic coherence time is
\begin{align}
	\tau_a \sim \frac{c^2}{f_a\langle \left|\bs{v}_n\right|^2\rangle} \approx \frac{2c^2}{f_a 3v_0^2} \approx \frac{1.2 \times 10^6}{f_a}.
\end{align}
The integrated power using Eq.~\eqref{eq:integrated_power_time} is $4\times 10^2$ aT$^2$, which converts to a $g_\text{ae}\approx 6.98\times 10^{-10}$ using the actual $\langle v^2\rangle$ discussed at Eq.~\eqref{eq:velocity}. Note that this is slightly different compared to the injected ALP, illustrating the stochastic behaviour. Repeatedly generating this pseudo magnetic field and averaging the results converges to the actual value for $g_\text{ae}$.

\subsubsection{Distribution of ALP in the frequency domain}
\label{ASSS:distribution_ALP}

The Fourier transform, with $f$ the frequency, of the pseudo magnetic field in a single direction is
\begin{align}
	\mathcal{F}\left(B_a\right) = \sqrt{2}\frac{g_\text{ae}}{\alpha} \frac{1}{\sqrt{N_\text{ALP}}} \sum_n^{N_\text{ALP}} \frac{v_n}{\sqrt{\langle v^2\rangle}} \frac{1}{2} \left[e^{i\phi_n}\delta\left(f-f_n\right)+e^{-i\phi_n}\delta\left(f+f_n\right)\right].
	\label{eq:FourierTransformAmplitude}
\end{align}
For a specific frequency $f_n$, which has $N_f$ occurrences, the amplitude $A_a$ is
\begin{align}
	\mathcal{A}_a\left(f_n\right) &= \sqrt{2}\frac{g_\text{ae}}{\alpha} \frac{1}{\sqrt{N_\text{ALP}}} \sum_n^{N_f} \frac{v_n}{\sqrt{\langle v^2\rangle}} \frac{1}{2} e^{\pm i\phi_n}\nonumber\\
	&= \sqrt{2}\frac{g_\text{ae}}{\alpha} \frac{1}{\sqrt{N_\text{ALP}}} \frac{v_n}{\sqrt{\langle v^2\rangle}} \frac{1}{2} \sum_n^{N_f} \left(\cos{\phi_n} \pm i\sin{\phi_n}\right)\nonumber\\
	&= \frac{1}{\sqrt{2}} \frac{g_\text{ae}}{\alpha} \frac{1}{\sqrt{N_\text{ALP}}} \frac{v_n}{\sqrt{\langle v^2\rangle}} \left(\sum_n^{N_f} \cos{\phi_n} \pm i \sum_n^{N_f}\sin{\phi_n}\right).
\end{align}
The $\pm$-sign depends on whether the frequency is positive of negative. Since the frequency depends on the velocity, see Eq.~\eqref{eq:fn}, $v_n$ can be taken out of the sum, while $\phi_n$ remains as it is considered to be uniformly distributed over its range ($\phi_n \in \left[0,2\pi\right)$). Given the central limit theorem, the sum of $N$ random numbers from any distribution is approximately normally distributed with mean $N\mu$ and variance $N\sigma^2$, where $\mu$ and $\sigma^2$ are the mean and variance of the original distribution. Thus, with $N_f\gg1$ given the ultra-low mass regime, we can indicate the distribution of the amplitude as
\begin{align}
	\mathcal{A}_a\left(f_n\right) &\equiv \frac{1}{\sqrt{2}} \frac{g_\text{ae}}{\alpha} \frac{1}{\sqrt{N_\text{ALP}}} \frac{v_n}{\sqrt{\langle v^2\rangle}}  \left[\mathcal{N}\left(0,\frac{1}{2}N_f\right)\pm i\mathcal{N}\left(0,\frac{1}{2}N_f\right)\right]\nonumber\\
	&= \frac{1}{\sqrt{2}} \frac{g_\text{ae}}{\alpha} \frac{1}{\sqrt{N_\text{ALP}}} \frac{v_n}{\sqrt{\langle v^2\rangle}} \sqrt{\frac{N_f}{2}} \left[\mathcal{N}\left(0,1\right)\pm i\mathcal{N}\left(0,1\right)\right],
	\label{eq:distribution_amplitude_ALP}
\end{align}
with $\mathcal{N}\left(\mu,\sigma^2\right)$ a normal distribution, $\mathcal{N}\left(0,1\right)$ a standard normal distribution, and the mean and the variance of the $\cos{\phi_n}$ and $\sin{\phi_n}$ for a uniform distribution of $\phi_n \in \left[0,2\pi\right)$ are $0$ and $1/2$. Thus, the distribution of the amplitude can be written as a standard normal distribution in both quadratures, scaled with some factor.

As clear from Eq.~\eqref{eq:conversion_P_gae}, we are interested in the power, which is the sum of the square of the two quadratures. The sum of the square of two standard normal distributions results in a chi-squared distribution with $2$ degrees of freedom, written as $\chi^2_2$. Thus, the distribution for the average power is (same for positive and negative frequencies)
\begin{align}
	\langle\mathcal{P}_a\left(f_n\right)\rangle\,[\text{T}^2] &\equiv \frac{1}{2} \frac{g_\text{ae}^2}{\alpha^2} \frac{1}{N_\text{ALP}} \frac{v_n^2}{\langle v^2\rangle} \frac{N_f}{2} \langle\chi^2_2\rangle = \frac{1}{2} \frac{g_\text{ae}^2}{\alpha^2} \frac{1}{N_\text{ALP}} \frac{v_n^2}{\langle v^2\rangle} N_f,
	\label{eq:power_expected_fn}
\end{align}
since the expected value of a chi-squared distribution equals its degrees of freedom, hence $\langle\chi^2_2\rangle=2$.

\begin{figure*}[ht]
	\includegraphics{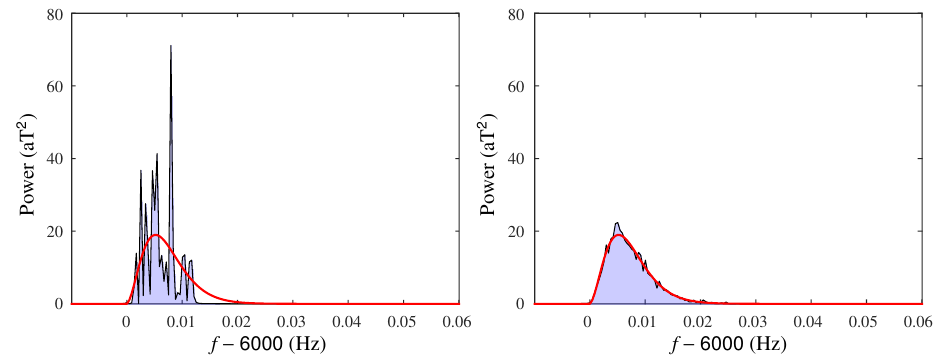}
	\caption{\label{AFigure:ALP_signal_freq}(Left) Power spectrum (black line) of the pseudo magnetic field from Fig.~\ref{AFigure:ALP_signal}, showing the frequency region around the ALP lineshape. As there is no noise, all power is located within this lineshape (blue shaded area). The expected lineshape is plotted on top (red line). The difference due to the stochastic behaviour and the limited measurement time are visible. (Right) Averaging $100$ power spectra of different data with the same ALP parameters converges towards the expected lineshape. Note that the same shape appears for the equivalent negative frequency.}
\end{figure*}

The total average power in the time domain and in the frequency domain are the same due to Parseval's theorem. Therefore, we can compute the expected average power due to the ALP by summing over all frequencies (note that for each $n$ in Eq.~\eqref{eq:FourierTransformAmplitude}, there are both a positive and a negative frequency)
\begin{align}
	\langle\mathcal{P}_a\rangle\,[\text{T}^2] &= \sum_{n}^{N_\text{ALP}/N_f}\langle\mathcal{P}_a\left(f_n\right)\rangle = 2 \sum_{n}^{N_\text{ALP}/N_f} \frac{1}{2} \frac{g_\text{ae}^2}{\alpha^2} \frac{1}{N_\text{ALP}} \frac{v_n^2}{\langle v^2\rangle} N_f\nonumber\\
	&= \frac{g_\text{ae}^2}{\alpha^2} \frac{N_f}{N_\text{ALP}\langle v^2\rangle} \sum_{n}^{N_\text{ALP}/N_f} v_n^2 = \frac{g_\text{ae}^2}{\alpha^2} \frac{N_f}{N_\text{ALP}\langle v^2\rangle} \frac{N_\text{ALP}\langle v^2\rangle}{N_f}\nonumber\\
	&= \frac{g_\text{ae}^2}{\alpha^2}.
\end{align}
This is the same result as derived from the time domain as given in Eq.~\eqref{eq:conversion_P_gae}. In Fig.~\ref{AFigure:ALP_signal_freq}, the power spectrum is plotted for the signal from Fig.~\ref{AFigure:ALP_signal}. Integrating the power spectrum gives $4\times 10^2$ aT$^2$, which is exactly the same as the time-domain calculated power, as expected from Parseval's theorem.

In Fig.~\ref{AFigure:ALP_signal_freq}, an important facet is visualised: the power of an ALP of a certain frequency $f_a$ resides within a localised (in frequency) lineshape. Note that the same shape appears at the negative frequency. The reason is that the velocity $v_n$ follows a distribution, see Eqs.~\eqref{eq:distribution}~and~Eqs.~\eqref{eq:distribution_lab}, thus the relative magnitude of the power follows an expected lineshape in the frequency domain which depends on this distribution. This has been investigated in~\cite{gramolin2022spectral}. For the gradient of the ALP, which we are studying, the lineshape $\lambda$ follows from
\begin{align}
	\lambda\left(f, f_a, \theta\right) &= \lambda_\text{a}\frac{2c^2}{\langle v^2\rangle}\frac{\left|f\right|-f_a}{f_a}\times\left[\cos^2{\theta}-\frac{1}{Y}\left(\coth{Y}-\frac{1}{Y}\right)\left(2-3\sin^2{\theta}\right)\right],
	\label{eq:lineshape_grad}\\
	\lambda_\text{a}\left(f, f_a\right) &= \frac{c^2}{\sqrt{\pi}v_0\left|\bs{v}_\text{lab}\right|f_a}e^{-\frac{Y^2v_0^2}{4\left|\bs{v}_\text{lab}\right|^2}-\frac{\left|\bs{v}_\text{lab}\right|^2}{v_0^2}}\sinh{Y},
	\label{eq:lineshape}\\
	Y\left(f, f_a\right) &= \frac{2c\left|\bs{v}_\text{lab}\right|}{v_0^2} \sqrt{\frac{2\left(\left|f\right|-f_a\right)}{f_a}}.
	\label{eq:lineshape_beta}
\end{align}
Here, $\theta$ is the angle between the direction of the laboratory velocity of the ALP field and the sensitive axis of the detector, and $\left|\bs{v}_\text{lab}\right|$ is the magnitude of the relative velocity of the laboratory moving through the dark matter halo. This lineshape is normalised for a given $f_a$ and $\theta$, thus $\int_{-\infty}^{\infty}\lambda\left(f, f_a, \theta\right)df=1$. Thus, to derive the power of the ALP from the frequency spectrum, only the frequencies within this lineshape need to be integrated (or summed for sampled data). The integral starts at the ALP frequency $-f_a$/$f_a$, as the lineshape is zero after/before, and although technically the final frequency is at $-\infty$/$\infty$, the lineshape goes to zero quickly, so the final frequencies for the negative and positive part of the integral are chosen depending on the desired accuracy.

Because $\frac{N_fv_n^2}{N_\text{ALP}\langle v^2\rangle}$ gives the fraction of the total power that resides within this frequency, while $\lambda$, which is normalised, can be interpreted as a probability density function, $\lambda_f=\int_{f_n}^{f_n+\Delta f}\lambda df$ gives an equivalent fraction given a frequency range. Thus, we can rewrite the distribution for the amplitude as, with as starting point the rewritten Eq.~\eqref{eq:distribution_amplitude_ALP}
\begin{align}
	\mathcal{A}_a\left(f_n\right) &\equiv \frac{1}{2} \frac{g_\text{ae}}{\alpha} \frac{\sqrt{N_f}v_n}{\sqrt{N_\text{ALP}\langle v^2\rangle}} \left[\mathcal{N}\left(0,1\right)\pm i\mathcal{N}\left(0,1\right)\right]\nonumber\\
	&= \frac{1}{2} \sqrt{\langle\mathcal{P}_a\rangle}\sqrt{\lambda_f} \left[\mathcal{N}\left(0,1\right)\pm i\mathcal{N}\left(0,1\right)\right]\nonumber\\
	&= \mathcal{N}\left(0,\frac{\langle\mathcal{P}_a\rangle}{4} \lambda_f\right) + i\mathcal{N}\left(0,\frac{\langle\mathcal{P}_a\rangle}{4} \lambda_f\right).
	\label{eq:distribution_amplitude_ALP_final}
\end{align}

Finally, since we work with real (non-imaginary) data, the Fourier transform is Hermitian symmetric in frequency. Therefore, we work with only the positive frequencies while doubling the power to maintain the total power. For the lineshape from Eq.~\eqref{eq:lineshape}, an additional factor of $2$ needs to be added to take this into account, such that $\int_{0}^{\infty}\lambda\left(f, f_a, \theta\right)df=1$.

\subsubsection{Velocities}
\label{ASSS:velocities}

Our laboratory is not stationary in the galactic rest frame. Therefore, to calculate $\langle v^2\rangle$ for the sensitive axis of our detector, we adjust its distribution from Eq.~\eqref{eq:distribution} with the movement of the laboratory
\begin{align}
	\mathbb{PDF}\left(v_i\right)dv_i = \frac{1}{\sqrt{2\pi\sigma_v^2}} e^{-\frac{\left(v_i-v_{\text{lab}, i}\right)^2}{2\sigma_v^2}}dv_i
	\label{eq:distribution_lab},
\end{align}
which gives for $\langle v^2\rangle$ in any specific direction, see Eq.~\eqref{eq:moment_second}
\begin{align}
	\langle v^2\rangle = \mu^2 + \sigma^2 = v_\text{lab}^2 + \frac{v_0^2}{2}
	\label{eq:velocity}
\end{align}
with $v_\text{lab}$ the laboratory velocity in the chosen direction, which is $v_\text{lab}=\left|\bs{v}_\text{lab}\right|\cos{\theta}$ for the sensitive axis of the detector.

Finally, $\bs{v}_\text{lab}$ and $\theta$ need to be calculated, which depend on the location of the laboratory and the sensitive axis. In our case, the sensitive axis is perpendicular to the surface of the earth (so the towards the zenith), while the location is at (latitude, longitude), in our case $(52.516929^\circ \text{N}, 13.319471^\circ \text{E})$. For this, we follow the method e.g. described in~\cite{knirck2018directional}.

In short, we first add the galactic rotation velocity (which is $\left[0,v_0,0\right]$), the Solar peculiar velocity, and the Earth revolution velocity (which depends on the time), all in galactic coordinates. Then, we convert this to the laboratory coordinates via equatorial coordinates. The latter is performed by a matrix, and the former by a matrix that depends on the latitude and the local apparent sidereal time. This time depends on the longitude and on the time, where one should note that the time used in its calculation is in Universal Time (not the local time for the longitude). Finally, the rotational velocity in laboratory coordinates is added. The resulting $\bs{v}_\text{lab}$ is given in a coordinate system of north, west and zenith. Finally, the angle $\theta$ follows directly from the known sensitive axis direction.

\subsubsection{Noise}
\label{ASSS:noise}

For our noise model, we assume that it is represented by an independent random variable for each quadrature of the amplitude. Moreover, we assume that for different frequency bins, whether for different frequencies or the same frequency from different measurements, the random variables are independent as well. However, we make no assumptions about its distribution, except that for bins within a lineshape they have the same second raw moment (but each quadrature can have a different second raw moment). The latter choice keeps the mathematics clearer, while it is a reasonable assumption. It only (though importantly) potentially affects Eqs.~\eqref{eq:na_var_simple}, \eqref{eq:na_var_filtopt}, \eqref{eq:na_var_averaging}, \eqref{eq:na_var_final} and \eqref{eq:na_var_gae}. When the distribution is different between measurements, Eqs.~\eqref{eq:na_var_simple}~and~\eqref{eq:na_var_filtopt} remain the same, while Eqs.~\eqref{eq:na_var_averaging}, \eqref{eq:na_var_final} and \eqref{eq:na_var_gae} need minor adjustments.

\subsubsection{Statistics intermezzo}
\label{ASSS:statistics_intermezzo}

Here, we give a short reminder of the statistics relevant for the analysis in the next section, including the used notation. Assume we have a random variable $X$, its $n$th raw moment is calculated by
\begin{align}
	\mu_n^\prime\left(X\right) &= \mathbb{E}\left(X^n\right) = \int_{-\infty}^{\infty} x^n \mathbb{PDF}\left(x\right)dx
\end{align}
with $\mathbb{E}$ an expected value, $x$ a possible value, and $\mathbb{PDF}\left(x\right)$ its probability density function.

Two common properties are the mean, which is the first raw moment
\begin{align}
	\mu_1^\prime\left(X\right) &= \mathbb{E}\left(X\right)=\mu
	\label{eq:moment_first}
\end{align}
and the variance $\mathbb{VAR}$
\begin{align}
	\mathbb{VAR}\left(X\right)=\int_{-\infty}^{\infty} \left(x-\mu\right)^2 \mathbb{PDF}\left(x\right)dx=\mu_2^\prime - \left(\mu_1^\prime\right)^2=\sigma^2.
	\label{eq:variance}
\end{align}
For the latter, the second raw moment is
\begin{align}
	\mu_2^\prime\left(X\right) &= \mu^2 + \sigma^2.
	\label{eq:moment_second}
\end{align}

The ALP's amplitude's quadratures have normal (Gaussian) distributions, which have two parameters: a mean $\mu$ (the first raw moment) and a variance $\sigma^2$. For this special case, we have the following expressions for the third and fourth raw moments
\begin{align}
	\mu_3^\prime\left(X\right) &= \mu^3 + 3\mu\sigma^2,
	\label{eq:moment3_normal}\\
	\mu_4^\prime\left(X\right) &= \mu^4 + 6\mu^2\sigma^2 + 3\sigma^4.
	\label{eq:moment4_normal}
\end{align}

When scaling $X$ by a constant $a$, we have
\begin{align}
	\mathbb{E}\left(aX\right) &= a\mathbb{E}\left(X\right),
	\label{eq:mean_scaling}\\
	\mathbb{VAR}\left(aX\right) &= a^2\mathbb{VAR}\left(X\right),
	\label{eq:var_scaling}\\
	\mu_n^\prime\left(aX\right) &= a^n\mu_n^\prime\left(X\right).
	\label{eq:moment_scaling}
\end{align}
Variables are independent when their distributions do not depend on each other, in which case $\mathbb{E}\left(X_1X_2\right)=\mathbb{E}\left(X_1\right)\mathbb{E}\left(X_2\right)$. When adding $N$ independent variables $X_i$, we have
\begin{align}
	\mathbb{E}\left(\sum_{i}X_i\right) &= \sum_{i}\mathbb{E}\left(X_i\right),
	\label{eq:mean_summing}\\
	\mathbb{VAR}\left(\sum_{i}X_i\right) &= \sum_{i}\mathbb{VAR}\left(X_i\right).
	\label{eq:var_summing}
\end{align}
On the other hand, for the raw moments, there are cross terms from the second moment. The first four raw moments for adding two independent variables $X_1$ and $X_2$ are (by expanding the power $n$, e.g. using Newton's binomial theorem)
\begin{align}
	\mu_1^\prime\left(X_1+X_2\right) &= \mu_1^\prime\left(X_1\right) + \mu_1^\prime\left(X_2\right),
	\label{eq:moment1_summing}\\
	\mu_2^\prime\left(X_1+X_2\right) &= \mu_2^\prime\left(X_1\right) + 2\mu_1^\prime\left(X_1\right)\mu_1^\prime\left(X_2\right) + \mu_2^\prime\left(X_2\right),
	\label{eq:moment2_summing}\\
	\mu_3^\prime\left(X_1+X_2\right) &= \mu_3^\prime\left(X_1\right) + 3\mu_2^\prime\left(X_1\right)\mu_1^\prime\left(X_2\right) + 3\mu_1^\prime\left(X_1\right)\mu_2^\prime\left(X_2\right) + \mu_3^\prime\left(X_2\right),
	\label{eq:moment3_summing}\\
	\mu_4^\prime\left(X_1+X_2\right) &= \mu_4^\prime\left(X_1\right) + 4\mu_3^\prime\left(X_1\right)\mu_1^\prime\left(X_2\right) + 6\mu_2^\prime\left(X_1\right)\mu_2^\prime\left(X_2\right) + 4\mu_1^\prime\left(X_1\right)\mu_3^\prime\left(X_2\right) + \mu_4^\prime\left(X_2\right).
	\label{eq:moment4_summing}
\end{align}

\subsubsection{Analysis}
\label{ASSS:analysis}

As mentioned in the previous sections, power is the quantity of interest, because it relates to the coupling constant via Eq.~\eqref{eq:conversion_P_gae}, while powers can be summed and averaged. We use multiple measurement runs to improve the accuracy. The power in a single frequency bin $i$ for measurement $j$ is the base random variable. It is calculated by summing the square of both quadratures of the amplitude spectrum, and doubling the result to combine the power for the positive and negative frequencies, as described before. Thus, the expected power for each quadrature is given by the second raw moment of the amplitude distribution. As long as these distributions for both quadratures are independent from each other, this expected power and the variance follow directly from Eqs.~\eqref{eq:mean_summing}~and~\eqref{eq:var_summing}, where the two summed variables are the second raw moments for the real part ($\text{R}$) and the imaginary part ($\text{I}$). Thus, its expected power is
\begin{align}
	\mathbb{E}\left(P_{ij}\right) &= 2\sum_{q=\text{R, I}} \mu_2^\prime\left(X_{qij}\right)
	\label{eq:expectedpower_per_bin}
\end{align}
and, given that the second raw moment of the second raw moment is the fourth raw moment, its variance is
\begin{align}
	\mathbb{VAR}\left(P_{ij}\right) &= 4\sum_{q=\text{R, I}} \left(\mu_4^\prime\left(X_{qij}\right) - \left[\mu_2^\prime\left(X_{qij}\right)\right]^2\right).
	\label{eq:variance_per_bin}
\end{align}

Without assumptions about the noise distribution, the above equations are valid for them. Hence, they are
\begin{align}
	\mathbb{E}\left(P_{\text{noise, }ij}\right) &= 2\sum_{q=\text{R, I}} \mu_2^\prime\left(X_{\text{noise, }qij}\right),
	\label{eq:expectedpower_per_bin_noise}\\
	\mathbb{VAR}\left(P_{\text{noise, }ij}\right) &= 4\sum_{q=\text{R, I}} \left(\mu_4^\prime\left(X_{\text{noise, }qij}\right) - \left[\mu_2^\prime\left(X_{\text{noise, }qij}\right)\right]^2\right).
	\label{eq:variance_per_bin_noise}
\end{align}

The ALP distribution is a normal distribution with zero mean and a variance of $\langle\mathcal{P}_a\rangle \lambda_i / 4$ for each quadrature, see Eq.~\eqref{eq:distribution_amplitude_ALP_final}. Thus, the second and fourth raw moments follow from Eqs.~\eqref{eq:moment_second}~and~\eqref{eq:moment4_normal} with $\mu=0$. Therefore, we get
\begin{align}
	\mathbb{E}\left(P_{\text{ALP, }ij}\right) &= 2\sum_{q=\text{R, I}} \frac{\langle\mathcal{P}_a\rangle}{4} \lambda_i = \langle\mathcal{P}_a\rangle \lambda_i,
	\label{eq:expectedpower_per_bin_ALP}\\
	\mathbb{VAR}\left(P_{\text{ALP, }ij}\right) &= 4\sum_{q=\text{R, I}} 2\frac{\langle\mathcal{P}_a\rangle^2}{16} \lambda_i^2 = \langle\mathcal{P}_a\rangle^2 \lambda_i^2.
	\label{eq:variance_per_bin_ALP}
\end{align}

For actual data, there are both noise and a potential ALP. The distributions for their amplitudes are independent of each other. Moreover, the mean, thus first raw moment, for the ALP distribution is zero, as is the third (and any odd) raw moment, see Eq.~\eqref{eq:moment3_normal}. Hence, with $X_1$ the random variable for the noise and $X_2$ for the ALP, we get for the second and fourth moments using Eqs.~\eqref{eq:moment2_summing}~and~\eqref{eq:moment4_summing}
\begin{align}
	\mu_2^\prime\left(X_{\text{noise, }qij}+X_{\text{ALP, }qij}\right) &= \mu_2^\prime\left(X_{\text{noise, }qij}\right) + \frac{\langle\mathcal{P}_a\rangle}{4} \lambda_i,
	\label{eq:moment2_na}\\
	\mu_4^\prime\left(X_{\text{noise, }qij}+X_{\text{ALP, }qij}\right) &= \mu_4^\prime\left(X_{\text{noise, }qij}\right) + 6\mu_2^\prime\left(X_{\text{noise, }qij}\right)\frac{\langle\mathcal{P}_a\rangle}{4} \lambda_i + 3\frac{\langle\mathcal{P}_a\rangle^2}{16} \lambda_i^2.
	\label{eq:moment4_na}
\end{align}
In other words, the second moments add (due to the zero mean of the ALP distribution), while the fourth moment and variance, have a cross term. Thus, we get
\begin{align}
	\mathbb{E}\left(P_{\text{n+a, }ij}\right) &= \mathbb{E}\left(P_{\text{noise, }ij}\right) + \mathbb{E}\left(P_{\text{ALP, }ij}\right),
	\label{eq:expectedpower_per_bin_na}\\
	\mathbb{VAR}\left(P_{\text{n+a, }ij}\right) &= 4\sum_{q=\text{R, I}} \left(\mu_4^\prime\left(X_{qij}\right) - \left[\mu_2^\prime\left(X_{qij}\right)\right]^2\right)\nonumber\\
	&= 4\sum_{q=\text{R, I}} \mu_4^\prime\left(X_{\text{noise, }qij}\right) + 6\mu_2^\prime\left(X_{\text{noise, }qij}\right)\frac{\langle\mathcal{P}_a\rangle}{4} \lambda_i + 3\frac{\langle\mathcal{P}_a\rangle^2}{16} \lambda_i^2 - \left[\mu_2^\prime\left(X_{\text{noise, }qij}\right) + \frac{\langle\mathcal{P}_a\rangle}{4} \lambda_i\right]^2\nonumber\\
	&= 4\sum_{q=\text{R, I}} \mu_4^\prime\left(X_{\text{noise, }qij}\right) - \left[\mu_2^\prime\left(X_{\text{noise, }qij}\right)\right]^2 + 4\mu_2^\prime\left(X_{\text{noise, }qij}\right)\frac{\langle\mathcal{P}_a\rangle}{4} \lambda_i + 2\frac{\langle\mathcal{P}_a\rangle^2}{16} \lambda_i^2\nonumber\\
	&= \mathbb{VAR}\left(P_{\text{noise, }ij}\right) + 2 \mathbb{E}\left(P_{\text{noise, }ij}\right) \mathbb{E}\left(P_{\text{ALP, }ij}\right) + \mathbb{VAR}\left(P_{\text{ALP, }ij}\right).
	\label{eq:variance_per_bin_na}
\end{align}

Our data consist of $N$ measurement runs taken at times further apart than the characteristic coherence time of dark matter in the investigated frequency range. Moreover, the total power for a potential ALP for a certain frequency $f_a$ is divided over $M$ frequency bins, depending on the linewidth as illustrated in Fig.~\ref{AFigure:ALP_signal_freq}. Therefore, our ultimate random variable of interest for the analysis, which is a total power based on these subpowers, can be described via a weighting matrix $\bf{A}$ and a variable matrix $\bf{P}$ as follows
\begin{align}
	\bf{A} &= \begin{bmatrix}
		A_{11} & A_{12} & \cdots & A_{1N} \\
		A_{21} & A_{22} & \cdots & A_{2N} \\
		\vdots & \vdots & \ddots & \vdots \\
		A_{M1} & A_{M2} & \cdots & A_{MN} \\
	\end{bmatrix},\\
	\bf{P} &= \begin{bmatrix}
		P_{11} & P_{12} & \cdots & P_{1N} \\
		P_{21} & P_{22} & \cdots & P_{2N} \\
		\vdots & \vdots & \ddots & \vdots \\
		P_{M1} & P_{M2} & \cdots & P_{MN} \\
	\end{bmatrix},\\
	P &= \langle\bf{A},\bf{P}\rangle_F,
	\label{eq:Frobenius}
\end{align}
where each column is the result from a different measurement run, while each row is a different frequency bin, and $\langle\cdot,\cdot\rangle_F$ is the Frobenius inner product. The latter calculates a weighted average over all $P_{ij}$, thus it combines the power in frequency bins $i$ for measurements $j$.

In our stated assumption, the distribution in each frequency bin and in each measurement run are independent. Then, we can apply Eqs.~\eqref{eq:mean_scaling}~and~\eqref{eq:mean_summing} once again to calculate the expected value for $P$
\begin{align}
	\mathbb{E}\left(P\right) &= \sum_{i}^{M}\sum_{j}^{N} A_{ij} \mathbb{E}\left(P_{ij}\right).
	\label{eq:mean_P_general}
\end{align}
Moreover, applying Eqs.~\eqref{eq:var_scaling}~and~\eqref{eq:var_summing}, we get for the variance
\begin{align}
	\mathbb{VAR}\left(P\right) &= \sum_{i}^{M}\sum_{j}^{N} A_{ij}^2 \mathbb{VAR}\left(P_{ij}\right).
	\label{eq:var_P_general}
\end{align}

For the case with only noise, irrespective of the weighting matrix, we can always define
\begin{align}
	\mathbb{E}\left(P_\text{noise}\right) &= \sum_{i}^{M}\sum_{j}^{N}A_{ij}\mathbb{E}\left(P_{\text{noise, }ij}\right) = \mathbb{E}_\text{noise},
	\label{eq:noise_mean_all}\\
	\mathbb{VAR}\left(P_\text{noise}\right) &= \sum_{i}^{M}\sum_{j}^{N}A_{ij}^2\mathbb{VAR}\left(P_{\text{noise, }ij}\right) = \mathbb{VAR}_\text{noise}.
	\label{eq:noise_var_all}
\end{align}

As a base example, we look at the weighting matrix where all measurement runs are averaged, while the power in each frequency bin is added. Additionally, all powers are multiplied by a conversion factor $C$ to potentially convert to another quantity. Now, the weighting matrix is
\begin{align}
	\bf{A} &= \begin{bmatrix}
		\frac{C}{N} & \frac{C}{N} & \cdots & \frac{C}{N} \\
		\frac{C}{N} & \frac{C}{N} & \cdots & \frac{C}{N} \\
		\vdots & \vdots & \ddots & \vdots \\
		\frac{C}{N} & \frac{C}{N} & \cdots & \frac{C}{N}
	\end{bmatrix}.
\end{align}

For the case with only ALPs, we get
\begin{align}
	\mathbb{E}\left(P_\text{ALP}\right) &= \sum_{i}^{M}\sum_{j}^{N}\frac{C}{N} \langle\mathcal{P}_a\rangle \lambda_i=C\langle\mathcal{P}_a\rangle = \mathbb{E}_\text{ALP},\\
	\mathbb{VAR}\left(P_\text{ALP}\right) &= \sum_{i}^{M}\sum_{j}^{N}\frac{C^2}{N^2} \langle\mathcal{P}_a\rangle^2 \lambda_i^2 = \left(C\langle\mathcal{P}_a\rangle\right)^2 \frac{1}{N}\sum_{i}^{M}\lambda_i^2 = \mathbb{VAR}_\text{ALP}.
\end{align}
And, using Eqs.~\eqref{eq:expectedpower_per_bin_na}~and~\eqref{eq:variance_per_bin_na}, for the data with noise and ALPs, we get
\begin{align}
	\mathbb{E}\left(P_\text{n+a}\right) &= \sum_{i}^{M}\sum_{j}^{N}\frac{C}{N}\left[\mathbb{E}\left(P_{\text{noise, }ij}\right) + \mathbb{E}\left(P_{\text{ALP, }ij}\right)\right] = \mathbb{E}_\text{noise} + \mathbb{E}_\text{ALP},
	\label{eq:na_mean_simple}\\
	\mathbb{VAR}\left(P_\text{n+a}\right) &= \sum_{i}^{M}\sum_{j}^{N}\frac{C^2}{N^2}\left[\mathbb{VAR}\left(P_{\text{noise, }ij}\right) + 2 \mathbb{E}\left(P_{\text{noise, }ij}\right) \mathbb{E}\left(P_{\text{ALP, }ij}\right) + \mathbb{VAR}\left(P_{\text{ALP, }ij}\right)\right]\nonumber\\
	&= \mathbb{VAR}_\text{noise} + 2\frac{\mathbb{E}_\text{noise}}{M} \mathbb{E}_\text{ALP} \frac{1}{N} + \mathbb{VAR}_\text{ALP}.
	\label{eq:na_var_simple}
\end{align}
For the last equality, the mentioned assumption that for the noise distribution $\mu_2^\prime\left(X_{\text{noise, }qij}\right)$ is the same for each $i$ within a lineshape is used. Remember that the lineshape is normalised ($\sum_{i}^{M}\lambda_i=1$). Thus, the power of the ALP is simply added to the power of the noise, while the variance adds the individual variances and a cross term.

However, combining frequency bins by summing is not optimal, instead matched filtering~\cite{turin1960introduction} is applied. Essentially, the signal-to-noise ratio of the summed power over the frequency bins is maximised. In each bin we have
\begin{align}
	\mathcal{P}_i = \lambda_i\langle\mathcal{P}_a\rangle + n_i
\end{align}
with $n_i$ the noise given its distribution with variance $\sigma_i^2$. Thus, the signal-to-noise ratio is
\begin{align}
	\mathbb{SNR}_i = \frac{\left(\lambda_i\langle\mathcal{P}_a\rangle\right)^2}{\sigma_i^2}.
\end{align}
We choose weights $w_i$ to combine all bins in a single variable, thus $P=\sum_{i}^{M}w_i\mathcal{P}_i$. For this sum, we get the following signal-to-noise ratio
\begin{align}
	\mathbb{SNR} = \frac{\left(\sum_{i}^{M}w_i\lambda_i\right)^2\langle\mathcal{P}_a\rangle^2}{\sum_{i}^{M}w_i^2\sigma_i^2}.
\end{align}
Applying Cauchy-Schwarz ($\left(\sum_{i}^{M}a_ib_i\right)^2\le\sum_{i}^{M}a_i^2\sum_{i}^{M}b_i^2$ with $a_i=w_i\sigma_i$ and $b_i=\lambda_i/\sigma_i$) gives
\begin{align}
	\mathbb{SNR} \le \frac{\sum_{i}^{M}w_i^2\sigma_i^2 \sum_{i}^{M}\lambda_i^2/\sigma_i^2 \langle\mathcal{P}_a\rangle^2}{\sum_{i}^{M}w_i^2\sigma_i^2}=\sum_{i}^{M}\mathbb{SNR}_i.
\end{align}
The maximum signal-to-noise ratio is reached at equality, which is the case when the vectors ($\bf{a}$ and $\bf{b}$) are linear dependent, thus $w_i\sigma_i=D\lambda_i/\sigma_i$ with $D$ a constant. We want the weighted sum of the power to conserve the actual power of a potential ALP, thus
\begin{align}
	\sum_{i}^{M} w_i\lambda_i\langle\mathcal{P}_a\rangle&=\langle\mathcal{P}_a\rangle \implies \sum_{i}^{M} w_i\lambda_i = D \sum_{i}^{M} \frac{\lambda_i^2}{\sigma_i^2} = 1 \implies
	D = \frac{1}{\sum_{i}^{M} \frac{\lambda_i^2}{\sigma_i^2}}.
\end{align}
Since we assume that the noise has the same distribution in bins within the lineshape, thus $\sigma_i = \sigma$, we can rewrite the weights as
\begin{align}
	w_i &= D \frac{\lambda_i}{\sigma^2} = \frac{1}{\sum_{i}^{M} \frac{\lambda_i^2}{\sigma^2}} \frac{\lambda_i}{\sigma^2} = \beta \lambda_i,
	\label{eq:weights}\\
	\beta &= \frac{1}{\sum_{i}^{M} \lambda_i^2}.
	\label{eq:beta_normalisation}
\end{align}
Note that therefore these weights $w_i$ do not have to add to $1$, as the sum over the $\lambda_i$s does.

Now, the weighting matrix becomes
\begin{align}
	\bf{A} &= \begin{bmatrix}
		\frac{C \beta \lambda_1}{N} & \frac{C \beta \lambda_1}{N} & \cdots & \frac{C \beta \lambda_1}{N} \\
		\frac{C \beta \lambda_2}{N} & \frac{C \beta \lambda_2}{N} & \cdots & \frac{C \beta \lambda_2}{N} \\
		\vdots & \vdots & \ddots & \vdots \\
		\frac{C \beta \lambda_M}{N} & \frac{C \beta \lambda_M}{N} & \cdots & \frac{C \beta \lambda_M}{N}
	\end{bmatrix},\, \begin{matrix}
		\sum_{i}^{M}\lambda_i=1 \\
		\beta = \frac{1}{\sum_{i}^{M} \lambda_i^2}
	\end{matrix}.
\end{align}

We recalculate the ALP and noise-plus-ALP expected values and variances for this matrix, and they are
\begin{align}
	\mathbb{E}\left(P_\text{ALP}\right) &= \sum_{i}^{M}\sum_{j}^{N}\frac{C\beta\lambda_i}{N} \langle\mathcal{P}_a\rangle \lambda_i=C\langle\mathcal{P}_a\rangle = \mathbb{E}_\text{ALP},\\
	\mathbb{VAR}\left(P_\text{ALP}\right) &= \sum_{i}^{M}\sum_{j}^{N}\frac{C^2\beta^2\lambda_i^2}{N^2} \langle\mathcal{P}_a\rangle^2 \lambda_i^2 = \left(C\langle\mathcal{P}_a\rangle\right)^2\frac{\beta^2}{N}\sum_{i}^{M}\lambda_i^4 = \mathbb{VAR}_\text{ALP},
	\label{eq:na_mean_filtopt}\\
	\mathbb{E}\left(P_\text{n+a}\right) &= \sum_{i}^{M}\sum_{j}^{N}\frac{C\beta\lambda_i}{N}\left[\mathbb{E}\left(P_{\text{noise, }ij}\right) + \mathbb{E}\left(P_{\text{ALP, }ij}\right)\right] = \mathbb{E}_\text{noise} + \mathbb{E}_\text{ALP},\\
	\mathbb{VAR}\left(P_\text{n+a}\right) &= \sum_{i}^{M}\sum_{j}^{N}\frac{C^2\beta^2\lambda_i^2}{N^2}\left[\mathbb{VAR}\left(P_{\text{noise, }ij}\right) + 2 \mathbb{E}\left(P_{\text{noise, }ij}\right)\mathbb{E}\left(P_{\text{ALP, }ij}\right) + \mathbb{VAR}\left(P_{\text{ALP, }ij}\right)\right]\nonumber\\
	&= \mathbb{VAR}_\text{noise} + 2\mathbb{E}_\text{noise}\mathbb{E}_\text{ALP}\frac{\beta}{N} \sum_{i}^{M}\lambda_i^3 + \mathbb{VAR}_\text{ALP}.
	\label{eq:na_var_filtopt}
\end{align}

The ALP coupling constant depends on $\langle v^2\rangle$, as shown around Eq.~\eqref{eq:conversion_P_gae}. This depends on the measurement time, and since each of the $N$ measurements is taken at a different time, the signal intensity differs between measurement runs. Therefore, it is not optimal (or even correct) to average the different measurement runs equally. Essentially, a higher velocity gives a higher power, which is scaled back when calculating the coupling-constant power:
\begin{align}
	\alpha^2 \left(\frac{g_\text{ae}^2}{\alpha^2} + n\right) = g_\text{ae}^2 + \alpha^2 n.
\end{align}
Thus we want to do a weighted average of variables with different noise variances. The weighted average of a random variable is
\begin{align}
	X = \sum_{j}^{N} \kappa_j X_j \text{ with } \sum_{j}^{N} \kappa_j = 1.
\end{align}
The variance of the combined variable is
\begin{align}
	\mathbb{VAR}\left(X\right) = \sum_{j}^{N} \kappa_j^2 \mathbb{VAR}\left(X_j\right).
\end{align}
Say the variance for each measurement run is $\sigma_j^2$. Now we want to minimise the combined variance, since that would give the best estimate (largest signal-to-noise ratio). We get
\begin{align}
	\min_\kappa\mathbb{VAR}\left(X\right) = \min_\kappa\sum_{j}^{N} \kappa_j^2 \sigma_j^2.
\end{align}
Minimising this for just two variables gives
\begin{align}
	\min_{\kappa_1,\kappa_2}\mathbb{VAR}\left(\kappa_1X_1 + \kappa_2X_2\right) &= \min_{\kappa_1} \kappa_1^2 \sigma_1^2 + \left(1-\kappa_1\right)^2 \sigma_2^2 \implies\\
	\kappa_1 &= \frac{\sigma_1^{-2}}{\sigma_1^{-2}+\sigma_2^{-2}},\\
	\kappa_2 &= \frac{\sigma_2^{-2}}{\sigma_1^{-2}+\sigma_2^{-2}}.
\end{align}
Adding more variables one by one yields
\begin{align}
	\kappa_j = \frac{\sigma_j^{-2}}{\sum_j\sigma_j^{-2}}.
\end{align}
For the case of the coupling constant within a linewidth, $\sigma_j=\alpha_j^2\sigma$. Apart from the velocity, $\alpha$ consists of constants, hence we get
\begin{align}
	\kappa_j = \frac{\langle v_j^2\rangle^{2}}{\sum_j\langle v_j^2\rangle^{2}}.
	\label{eq:kappa}
\end{align}

Now, the weighting matrix becomes
\begin{align}
	\bf{A} &= \begin{bmatrix}
		C \beta \lambda_1 \kappa_1 & C \beta \lambda_1 \kappa_2 & \cdots & C \beta \lambda_1 \kappa_N \\
		C \beta \lambda_2 \kappa_1 & C \beta \lambda_2 \kappa_2 & \cdots & C \beta \lambda_2 \kappa_N \\
		\vdots & \vdots & \ddots & \vdots \\
		C \beta \lambda_M \kappa_1 & C \beta \lambda_M \kappa_2 & \cdots & C \beta \lambda_M \kappa_N \\
	\end{bmatrix},\, \begin{matrix}
		\sum_{i}^{M}\lambda_i=1 \\
		\beta = \frac{1}{\sum_{i}^{M} \lambda_i^2} \\
		\sum_{j}^{N}\kappa_j=1
	\end{matrix}.
\end{align}

We recalculate the ALP and noise-plus-ALP expected values and variances for this matrix, and they are
\begin{align}
	\mathbb{E}\left(P_\text{ALP}\right) &= \sum_{i}^{M}\sum_{j}^{N}C\beta\lambda_i\kappa_j \langle\mathcal{P}_a\rangle \lambda_i=C\langle\mathcal{P}_a\rangle = \mathbb{E}_\text{ALP},\\
	\mathbb{VAR}\left(P_\text{ALP}\right) &= \sum_{i}^{M}\sum_{j}^{N}C^2\beta^2\lambda_i^2\kappa_j^2 \langle\mathcal{P}_a\rangle^2 \lambda_i^2 = \left(C\langle\mathcal{P}_a\rangle\right)^2\beta^2\sum_{j}^{N}\kappa_j^2\sum_{i}^{M}\lambda_i^4 = \mathbb{VAR}_\text{ALP},\\
	\mathbb{E}\left(P_\text{n+a}\right) &= \sum_{i}^{M}\sum_{j}^{N}C\beta\lambda_i\kappa_j\left[\mathbb{E}\left(P_{\text{noise, }ij}\right) + \mathbb{E}\left(P_{\text{ALP, }ij}\right)\right] = \mathbb{E}_\text{noise} + \mathbb{E}_\text{ALP},
	\label{eq:na_mean_averaging}\\
	\mathbb{VAR}\left(P_\text{n+a}\right) &= \sum_{i}^{M}\sum_{j}^{N}C^2\beta^2\lambda_i^2\kappa_j^2\left[\mathbb{VAR}\left(P_{\text{noise, }ij}\right) + 2 \mathbb{E}\left(P_{\text{noise, }ij}\right)\mathbb{E}\left(P_{\text{ALP, }ij}\right) + \mathbb{VAR}\left(P_{\text{ALP, }ij}\right)\right]\nonumber\\
	&= \mathbb{VAR}_\text{noise} + 2\mathbb{E}_\text{noise}\mathbb{E}_\text{ALP} \beta\sum_{j}^{N}\kappa_j^2 \sum_{i}^{M}\lambda_i^3 + \mathbb{VAR}_\text{ALP}.
	\label{eq:na_var_averaging}
\end{align}
Here, for the last equality, the mentioned assumption that for the noise distribution $\mu_2^\prime\left(X_{\text{noise, }qij}\right)$ is the same for each $i$ and $j$ within a lineshape is required.

Finally, the lineshape depends on the laboratory velocity and the angle of this velocity to the sensitive axis, and both depend on time. Hence, as each of the $N$ measurement runs is taken at a different time, the lineshape is different for each, thus $\lambda$ depends on the measurement run as well. Moreover, the expected average power $\langle\mathcal{P}_a\rangle$ could depend on the measurement run, and the conversion factor $C$ could be different for each measurement run. Now, the weighting matrix becomes
\begin{align}
	\bf{A} &= \begin{bmatrix}
		C_1 \beta_1 \lambda_{11} \kappa_1 & C_2 \beta_2 \lambda_{12} \kappa_2 & \cdots & C_N \beta_N \lambda_{1N} \kappa_N \\
		C_1 \beta_1 \lambda_{21} \kappa_1 & C_2 \beta_2 \lambda_{22} \kappa_2 & \cdots & C_N \beta_N \lambda_{2N} \kappa_N \\
		\vdots & \vdots & \ddots & \vdots \\
		C_1 \beta_1 \lambda_{M1} \kappa_1 & C_2 \beta_2 \lambda_{M2} \kappa_2 & \cdots & C_N \beta_N \lambda_{MN} \kappa_N \\
	\end{bmatrix},\, \begin{matrix}
		\sum_{i}^{M}\lambda_{ij}=1 \,\forall\, j\\
		\beta_j = \frac{1}{\sum_{i}^{M} \lambda_{ij}^2} \,\forall\, j \\
		\sum_{j}^{N}\kappa_j=1
	\end{matrix}.
	\label{eq:matrix_weight_final}
\end{align}

We recalculate the ALP and noise-plus-ALP expected values and variances for this matrix, and they are
\begin{align}
	\mathbb{E}\left(P_\text{ALP}\right) &= \sum_{i}^{M}\sum_{j}^{N}C_j\beta_j\lambda_{ij}\kappa_j \langle\mathcal{P}_a\rangle_j \lambda_{ij}=\sum_{j}^{N}C_j\langle\mathcal{P}_a\rangle_j\kappa_j = \mathbb{E}_\text{ALP},\\
	\mathbb{VAR}\left(P_\text{ALP}\right) &= \sum_{i}^{M}\sum_{j}^{N}C_j^2\beta_j^2\lambda_{ij}^2\kappa_j^2 \langle\mathcal{P}_a\rangle_j^2 \lambda_{ij}^2 = \sum_{j}^{N}\left(C_j\langle\mathcal{P}_a\rangle_j\right)^2\beta_j^2\kappa_j^2\sum_{i}^{M}\lambda_{ij}^4 = \mathbb{VAR}_\text{ALP},\\
	\mathbb{E}\left(P_\text{n+a}\right) &= \sum_{i}^{M}\sum_{j}^{N}C_j\beta_j\lambda_{ij}\kappa_j\left[\mathbb{E}\left(P_{\text{noise, }ij}\right) + \mathbb{E}\left(P_{\text{ALP, }ij}\right)\right] = \mathbb{E}_\text{noise} + \mathbb{E}_\text{ALP},
	\label{eq:na_mean_final}\\
	\mathbb{VAR}\left(P_\text{n+a}\right) &= \sum_{i}^{M}\sum_{j}^{N}C_j^2\beta_j^2\lambda_{ij}^2\kappa_j^2\left[\mathbb{VAR}\left(P_{\text{noise, }ij}\right) + 2 \mathbb{E}\left(P_{\text{noise, }ij}\right)\mathbb{E}\left(P_{\text{ALP, }ij}\right) + \mathbb{VAR}\left(P_{\text{ALP, }ij}\right)\right]\nonumber\\
	&= \mathbb{VAR}_\text{noise} + 2\frac{\mathbb{E}_\text{noise}}{\sum_{j}^{N}C_j\beta_j\kappa_j} \sum_{j}^{N}C_j^2\langle\mathcal{P}_a\rangle_j\beta_j^2\kappa_j^2\sum_{i}^{M}\lambda_{ij}^3 + \mathbb{VAR}_\text{ALP}.
	\label{eq:na_var_final}
\end{align}

For our case, we choose the conversion to be $C_j=\alpha_j^2$, with the $\alpha$ from Eq.~\eqref{eq:conversion_P_gae}. This $\alpha$ depends on the measurement run, as visible from Eqs.~\eqref{eq:conversion_factor}~and~\eqref{eq:velocity} given Earth's movement. It converts the expected average magnetic-field power to the expected coupling-constant power. Although the magnetic-field power can depend on measurement run $j$, the coupling constant, and hence its power, does not. Therefore, $\alpha_j^2\langle\mathcal{P}_a\rangle_j$ is independent of the measurement run, thus
\begin{align}
	C_j\langle\mathcal{P}_a\rangle_j = \alpha_j^2\langle\mathcal{P}_a\rangle_j = \langle\mathcal{P}_{a}^{g\text{ae}}\rangle = g_\text{ae}^2.
\end{align}
Now, the ALP and noise-plus-ALP expected values and variances are
\begin{align}
	\mathbb{E}\left(P_\text{ALP}\right) &= \sum_{j}^{N}C_j\langle\mathcal{P}_a\rangle_j\kappa_j = \langle\mathcal{P}_{a}^{g\text{ae}}\rangle = \mathbb{E}_\text{ALP},\\
	\mathbb{VAR}\left(P_\text{ALP}\right) &= \sum_{j}^{N}\left(C_j\langle\mathcal{P}_a\rangle_j\right)^2\beta_j^2\kappa_j^2\sum_{i}^{M}\lambda_{ij}^4 = \langle\mathcal{P}_{a}^{g\text{ae}}\rangle^2 \sum_{j}^{N}\beta_j^2\kappa_j^2\sum_{i}^{M}\lambda_{ij}^4 = \mathbb{VAR}_\text{ALP},\\
	\mathbb{E}\left(P_\text{n+a}\right) &= \mathbb{E}_\text{noise} + \mathbb{E}_\text{ALP},
	\label{eq:na_mean_gae}\\
	\mathbb{VAR}\left(P_\text{n+a}\right) &= \mathbb{VAR}_\text{noise} + 2\frac{\mathbb{E}_\text{noise}}{\sum_{j}^{N}C_j\beta_j\kappa_j} \sum_{j}^{N}C_j^2\langle\mathcal{P}_a\rangle_j\beta_j^2\kappa_j^2\sum_{i}^{M}\lambda_{ij}^3 + \mathbb{VAR}_\text{ALP}\nonumber\\
	&= \mathbb{VAR}_\text{noise} + 2\frac{\mathbb{E}_\text{noise}}{\sum_{j}^{N}\alpha_j^2\beta_j\kappa_j} \mathbb{E}_\text{ALP}\sum_{j}^{N}\alpha_j^2\beta_j^2\kappa_j^2\sum_{i}^{M}\lambda_{ij}^3 + \mathbb{VAR}_\text{ALP}.
	\label{eq:na_var_gae}
\end{align}

We can introduce the $BE\Sigma$QUID variables to simplify the equations for implementation.
\begin{align}
	B &= \sum_{j}^{N}\alpha_j^2\beta_j\kappa_j,
	\label{eq:B_besquid}\\
	E &= \sum_{j}^{N}\alpha_j^2\beta_j^2\kappa_j^2\sum_{i}^{M}\lambda_{ij}^3,
	\label{eq:E_besquid}\\
	\Sigma &= \sum_{j}^{N}\beta_j^2\kappa_j^2\sum_{i}^{M}\lambda_{ij}^4,
	\label{eq:S_besquid}\\
	\mathbb{E}\left(P_\text{n+a}\right) &= \mathbb{E}_\text{noise} + \langle\mathcal{P}_{a}^{g\text{ae}}\rangle,
	\label{eq:mu_besquid}\\
	\mathbb{VAR}\left(P_\text{n+a}\right) &= \mathbb{VAR}_\text{noise} + 2 \frac{\mathbb{E}_\text{noise}}{B}\langle\mathcal{P}_{a}^{g\text{ae}}\rangle E + \langle\mathcal{P}_{a}^{g\text{ae}}\rangle^2 \Sigma.
	\label{eq:VAR_besquid}
\end{align}

\begin{figure*}[h]
	\includegraphics{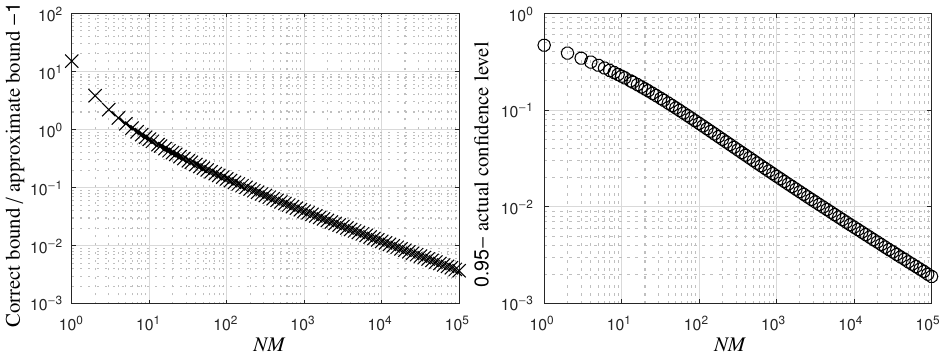}
	\caption{\label{AFigure:compare}The bounds for a confidence level of $95\%$, as explained in Section~\ref{ASS:exclusions}, are calculated using Eqs.~\eqref{eq:na_mean_simple}~and~\eqref{eq:na_var_simple}, while as approximation only the first term of Eq.~\eqref{eq:na_var_simple} is taken into account. As threshold ($\mathcal{P}_\text{meas}$ in Section~\ref{ASS:exclusions}), $\mathbb{E}_\text{noise}+3.35\sqrt{\mathbb{VAR}_\text{noise}}$ is chosen. The number of effective averages, so $NM$, is varied. (Left) The difference between the two bounds with respect to the approximate bound. The more averages, the better the approximation. (Right) The difference between the set confidence level of $95\%$ using the approximation and the actual confidence level calculated with the approximated bound while using the actual variance.}
\end{figure*}

To visualise the effect of the change in variance for the noise-plus-ALP case, we compare it to an approximation where the change in variance is ignored. For simplicity, Eqs.~\eqref{eq:na_mean_simple}~and~\eqref{eq:na_var_simple} are used, with noise taken to have $\mu=0$ and $\sigma=1$ for each quadrature. The results of this comparison are given in Fig.~\ref{AFigure:compare} for an increasing number of effective averages $NM$.

\subsection{Exclusion bounds}
\label{ASS:exclusions}

The previous section showed that the distribution of the combined power, Eq.~\eqref{eq:Frobenius}, depends on whether the data contain an ALP. An ALP raises the mean, see e.g. Eq.~\eqref{eq:mu_besquid}, and it also changes the variance, see e.g. Eq.~\eqref{eq:VAR_besquid}, so the noise-plus-ALP distribution is wider than the noise distribution. These distributions are required to set exclusion bounds. Below, we describe how we set the bounds and which distribution we use for the processed data.

\subsubsection{Modified frequentist bounds (the \texorpdfstring{$CL_s$}{CLs} technique)}

We set bounds on the ALP-electron coupling with the $CL_s$ method of Ref.~\cite{Read2000Bounds}, which we summarise here. For each ALP frequency, the test statistic is the combined power of Eq.~\eqref{eq:Frobenius}, and we compare two hypotheses. Under the noise-only hypothesis, this power follows a distribution with mean and variance given by Eqs.~\eqref{eq:noise_mean_all}~and~\eqref{eq:noise_var_all}. Under the noise-plus-ALP hypothesis, both the mean, Eq.~\eqref{eq:mu_besquid}, and the variance, Eq.~\eqref{eq:VAR_besquid}, are larger.

\begin{figure*}[ht]
	\includegraphics{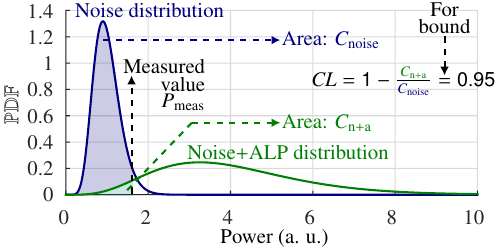}
	\caption{\label{AFigure:bounds_method}Illustration of the $CL_s$ method (repeated from Main \cref{fig:daily modulation timeseries CLS}d). The noise distribution gives $C_\text{noise}$, Eq.~\eqref{eq:confidence_noise}. The noise-plus-ALP distribution, with mean and variance from Eqs.~\eqref{eq:mu_besquid}~and~\eqref{eq:VAR_besquid}, depends on the ALP power and gives $C_\text{n+a}$, Eq.~\eqref{eq:confidence_na}. Increasing the ALP power until the confidence level of Eq.~\eqref{eq:confidence_limit} reaches the chosen value gives the exclusion bound on $g_\text{ae}$.}
\end{figure*}

Both hypotheses are evaluated at the measured power $\mathcal{P}_\text{meas}$ (Fig.~\ref{AFigure:bounds_method}) of each ALP frequency candidate. The probability of measuring at most $\mathcal{P}_\text{meas}$ is
\begin{align}
	C_\text{noise} &= \int_{-\infty}^{\mathcal{P}_\text{meas}} \mathbb{PDF}_\text{noise}(\mathcal{P})\,d\mathcal{P}
	\label{eq:confidence_noise}
\end{align}
for noise only, and
\begin{align}
	C_\text{n+a} &= \int_{-\infty}^{\mathcal{P}_\text{meas}} \mathbb{PDF}_\text{n+a}(\mathcal{P})\,d\mathcal{P}
	\label{eq:confidence_na}
\end{align}
for noise plus an ALP of a given power. An ALP of that power is excluded at the confidence level
\begin{align}
	CL &= 1-\frac{C_\text{n+a}}{C_\text{noise}}.
	\label{eq:confidence_limit}
\end{align}
We increase the coupling strength power $\langle\mathcal{P}_{a}^{g\text{ae}}\rangle$, see Eqs.~\eqref{eq:mu_besquid}~and~\eqref{eq:VAR_besquid}, until $CL$ reaches the chosen value, here 95\%, and convert this power into a bound on $g_\text{ae}$.

Normalising by $C_\text{noise}$ is what distinguishes $CL_s$ from a standard frequentist bound. If the noise happens to fluctuate low at some frequency, $C_\text{n+a}$ becomes small even for ALPs the experiment is not sensitive to, and a standard bound would exclude them. Dividing by $C_\text{noise}$, which is then also small, prevents this. As a result, the method is conservative: the true confidence level is at least the stated one~\cite{Read2000Bounds}.

\begin{figure*}[ht]
	\includegraphics{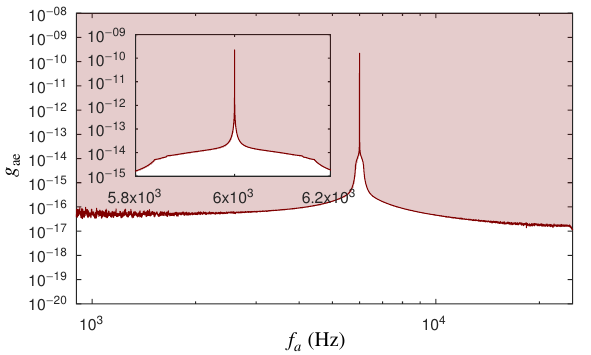}
	\caption{\label{AFigure:ALP_signal_bounds}Exclusion bounds for the simulated signal of Fig.~\ref{AFigure:ALP_signal}, without windowing. The plateau around the ALP frequency $f_a=6$~kHz arises because the ALP power leaks into neighbouring frequencies, which are used to estimate the noise distribution.}
\end{figure*}

The bound is set by the measured power at each frequency; it is not a detection statement, and candidates are identified separately, as above the $95\%$ global threshold of the noise distribution. As a test, we apply the method to the simulated signal of Fig.~\ref{AFigure:ALP_signal_freq}, which contains an ALP with $g_\text{ae}=7\times10^{-10}$ at $f_a=6000$~Hz. The resulting bound at this frequency is $g_\text{ae}\le9\times10^{-10}$ (Fig.~\ref{AFigure:ALP_signal_bounds}), which lies above the injected value, as it should.

\subsubsection{Distributions}
\label{ASSS:distributions}

The $CL_s$ method requires the full probability distributions of the combined power, not only its mean and variance. The mean and variance follow from the data and from the assumed ALP power, so we need a distribution family that is fixed by these two moments. We argue here that a gamma distribution is appropriate given certain assumptions, and verify these assumptions on data in Sec.~\ref{ASSS:data_distributions}.

We assume that the two quadratures of the complex amplitude spectrum are normally distributed, as expected for Gaussian noise. The ALP quadratures are also normally distributed with zero mean, Eq.~\eqref{eq:distribution_amplitude_ALP_final}, so the sum of noise and ALP is again normal. The power in one bin is the sum of the squares of the two quadratures. If both quadratures have the same mean $\mu$ and variance $\sigma^2$, this sum follows a scaled non-central chi-squared distribution with two degrees of freedom, whose moment-generating function is
\begin{align}
	\mathbb{MGF}_{\sigma^2\chi^2\left(q\right)}\left(t\right) &= \frac{1}{1-2\sigma^2t} \exp\!\left(\frac{q\sigma^2t}{1-2\sigma^2t}\right),
\end{align}
with non-centrality parameter $q=2\mu^2/\sigma^2$. The combined power of Eq.~\eqref{eq:Frobenius} is a weighted sum of $M \times N$ such independent variables, with weights $K_{ij}=\alpha_j^2\beta_j\lambda_{ij}\kappa_j$. Since the moment-generating function of a sum of independent variables is the product of their moment-generating functions,
\begin{align}
	\mathbb{MGF}_{\sum K_{ij}\sigma^2\chi^2\left(q\right)}(t) &= \prod_{i}^{M}\prod_{j}^{N} \frac{1}{1-2\sigma^2K_{ij}t} \exp\!\left(\frac{q\sigma^2K_{ij}t}{1-2\sigma^2K_{ij}t}\right).
\end{align}
If the quadratures are nearly central, $\mu\ll\sigma$ so that $q\approx0$, and all weights are similar, $K_{ij}\approx K$, this reduces to
\begin{align}
	\mathbb{MGF}_{\sum K_{ij}\sigma^2\chi^2\left(q\right)}(t) &\approx \frac{1}{\left(1-\theta_\Gamma t\right)^{\alpha_\Gamma}},
\end{align}
which is the moment-generating function of a gamma distribution with shape $\alpha_\Gamma=NM$ and scale $\theta_\Gamma=2\sigma^2K$. Because a moment-generating function determines its distribution uniquely, the combined power is then gamma distributed. When the weights differ moderately, we approximate the distribution by a gamma distribution with the same mean and variance, which fixes
\begin{align}
	\alpha_\Gamma &= \frac{\mathbb{E}^2\left(X\right)}{\mathbb{VAR}\left(X\right)},
	\label{eq:gamma_dist_para_alpha}\\
	\theta_\Gamma &= \frac{\mathbb{VAR}\left(X\right)}{\mathbb{E}\left(X\right)}.
	\label{eq:gamma_dist_para_theta}
\end{align}
For the noise distribution, the mean and variance are estimated from the data (Sec.~\ref{ASSS:data_distributions}); for the noise-plus-ALP distribution they follow from Eqs.~\eqref{eq:mu_besquid}~and~\eqref{eq:VAR_besquid}. The assumptions only need to hold locally, i.e., for the frequency bins within the lineshape that enter Eq.~\eqref{eq:Frobenius}.

\subsection{Implementation details for the analysis and exclusion bounds}
\label{ASS:implementation}

This section describes how the analysis is applied to the measured data: the windowing of the time series, the estimation of the noise distribution, a test by ALP injection, and the rejection of final candidates.

\subsubsection{Windowing}

We compute the power spectrum with a discrete Fourier transform (DFT), keeping only positive frequencies and doubling the power accordingly, as described below Eq.~\eqref{eq:distribution_amplitude_ALP_final}.

The DFT treats the measured time series as one period of a periodic signal. An ALP whose frequency is not an integer multiple of the frequency resolution, $\delta f = f_\text{sampling} / N_\text{points}$, therefore spreads its power over many bins (spectral leakage). For narrow lineshapes, which cover a single bin at low frequencies, part of the ALP power then falls outside the bins that are summed, which reduces the sensitivity. To reduce leakage, we multiply the time series by a Hann window $h$ before the DFT,
\begin{align}
	d_w\left[n\right] = d\left[n\right]h\left[n\right],
	\label{eq:window}
\end{align}
where $d[n]$ is the data point at time $t_n$. The window reduces the total power by the factor
\begin{align}
	\frac{1}{S_P} = \frac{1}{T}\int_{0}^{T} h^2\left(t\right)dt,
\end{align}
with $S_P=8/3$ for a Hann window. We correct for this loss of total power, so that Eq.~\eqref{eq:conversion_P_gae} remains valid. The power at frequency $f_k=k\,\delta f$ is then
\begin{align}
	\mathcal{P}_k = \frac{2S_P}{N_\text{points}^2} \left|\sum_{n=0}^{N_\text{points}-1} h_nd_n\, e^{-i2\pi kn/N_\text{points}}\right|^2 .
\end{align}

The window also redistributes the power of a single frequency over neighbouring bins, which changes the expected lineshape. This matters mainly at low frequencies: the lineshape has a width of order $1/\tau_a\sim f_a/10^6$, so it covers a single bin at low frequencies and many bins at high frequencies. We therefore circularly cross-correlate the lineshape of Eq.~\eqref{eq:lineshape} with the spectral response of the window $h_f$,
\begin{align}
	\lambda_\text{window}\left[k\right] &= \sum_{l=0}^{N_\text{points}-1} \lambda\left[l\right] h_\text{f}[\left(k+l\right)\mod{N_\text{points}}],\\
	h_\text{f}\left[k\right] &= e^{-i\pi k}\frac{\sin\left(\pi k\right)}{2\pi k\left(1-k^2\right)}.
\end{align}

\begin{figure*}[ht]
	\includegraphics{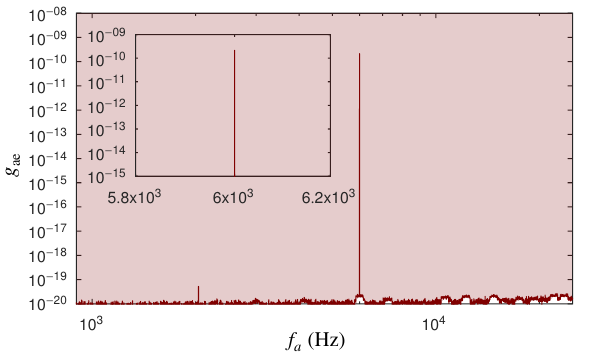}
	\caption{\label{AFigure:ALP_signal_bounds_window}Exclusion bounds for the simulated signal of Fig.~\ref{AFigure:ALP_signal}, with the time series windowed before the DFT. Compared with Fig.~\ref{AFigure:ALP_signal_bounds}, the plateau and its shoulders have disappeared, and the bound shows a narrow peak at the ALP frequency.}
\end{figure*}

Figure~\ref{AFigure:ALP_signal_bounds_window} shows the bounds for the same simulated signal as Fig.~\ref{AFigure:ALP_signal_bounds}, now with windowing. The ALP power is more localized in frequency, and the noise floor is lower.

\FloatBarrier

\subsubsection{Noise and noise-plus-ALP distributions}
\label{ASSS:data_distributions}

\begin{figure*}[ht]
	\includegraphics{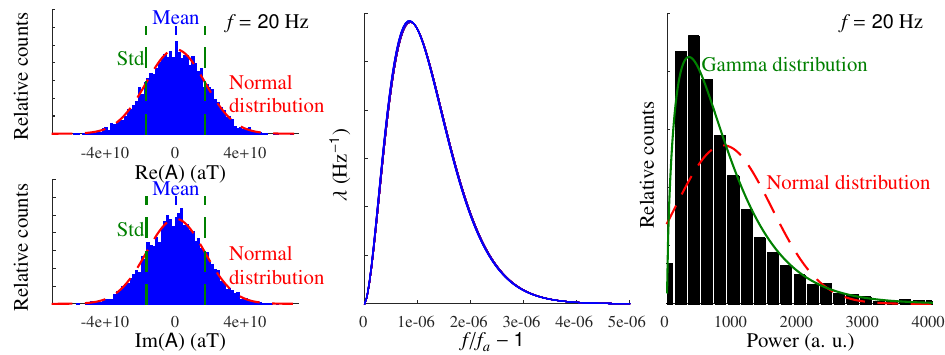}
	\caption{\label{AFigure:assumptions}Test of the assumptions behind the gamma distribution. (Left) Distributions of the real (top) and imaginary (bottom) parts of the complex amplitude spectrum. Both are well described by normal distributions with similar standard deviations, and the means are much smaller than this standard deviation. (Middle) Lineshapes for different measurement times within our data-taking campaign. (Right) Distribution of the combined power for $5{,}000$ adjacent frequencies, compared with a gamma distribution and a normal distribution with the same mean and variance.}
\end{figure*}

We now check on data the assumptions behind the gamma distribution of Sec.~\ref{ASSS:distributions}. Figure~\ref{AFigure:assumptions} shows the distributions of the two quadratures of the noise amplitude. Both are well described by normal distributions with equal widths $\sigma$, while the means are much smaller than this width, so that $q=2\mu^2/\sigma^2\approx0$.

The second assumption is that the weights $K_{ij}=\alpha_j^2\beta_j\lambda_{ij}\kappa_j$ are similar. The factors $\beta_j$ and $\lambda_{ij}$ are set by the lineshape, which depends on the time of the measurement. Figure \ref{AFigure:assumptions} shows that the lineshapes of our measurement runs differ only slightly. The factors $\alpha_j$ and $\kappa_j$ depend on the laboratory velocity, which varies by about 10\% between our measurement runs, see Main \cref{fig:daily modulation timeseries CLS}a. The variation in $K_{ij}$ is therefore small. It could be considerably larger for other measurement times or when combining data from different detectors. Finally, Fig.~\ref{AFigure:assumptions} shows the measured distribution of the combined power together with the gamma distribution that has the same mean and variance: the gamma distribution describes the data well, whereas e.g. a normal distribution does not. We therefore use gamma distributions for both $\mathbb{PDF}$s in Eqs.~\eqref{eq:confidence_noise}--\eqref{eq:confidence_limit}.

\begin{figure*}[ht]
	\includegraphics{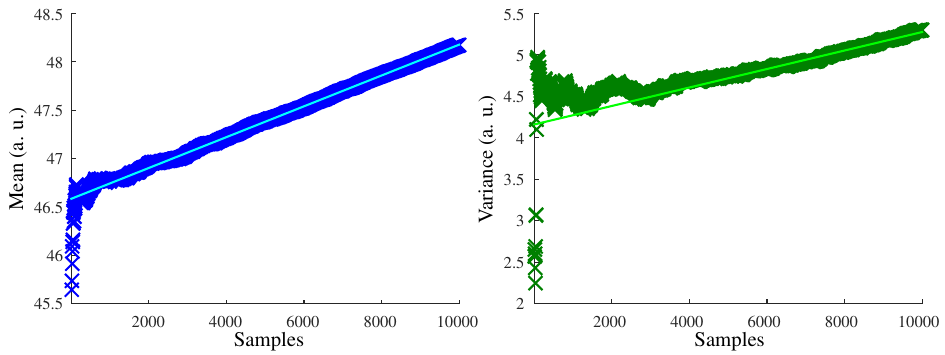}
	\caption{\label{AFigure:noise}Estimated mean (left) and variance (right) of the noise distribution at $10$~kHz as a function of the number of neighbouring frequencies used. Both increase linearly (solid lines: linear fits).}
\end{figure*}

The parameters of the noise distribution at a given frequency are estimated from neighbouring frequencies, excluding the frequency under investigation. Moreover, outliers are removed, as they would likely belong to a different distribution for specific frequencies. We compute the combined power, Eq.~\eqref{eq:Frobenius}, at frequencies spaced by a fraction $10^{-5}$ of the frequency. This spacing is ten times larger than the linewidth, $\sim10^{-6}f_a$, so the neighbouring values are independent. The number of neighbours is a trade-off: enough to estimate the mean and variance reliably, but few enough that the noise distribution does not change appreciably over the range used. Figure~\ref{AFigure:noise} shows that the estimated mean and variance increase linearly with the number of neighbours used. We take an equal numbers of neighbours below and above the frequency of interest. We use $5{,}000$ neighbours ($2{,}500$ on each side), for which the dependence is still linear, which is taken into account.

The mean and variance increase with frequency because of the factor $\beta_j$ in the weighting matrix, Eq.~\eqref{eq:matrix_weight_final}, which is proportional to frequency. At a fixed frequency resolution, the linewidth, and hence the number of bins in the lineshape, grows linearly with frequency. Doubling the frequency doubles the number of bins $M$ and, since $\lambda$ is normalised, halves each $\lambda_{ij}$, so that
\begin{align}
	\beta_j\left(f\right) = \frac{1}{\sum_{i}^{M} \lambda_{ij}^2}
	\quad\Rightarrow\quad
	\beta_j\left(2f\right) \approx \frac{1}{\sum_{i}^{2M} \left(\lambda_{ij}/2\right)^2} = 2\beta_j\left(f\right).
\end{align}

\FloatBarrier

\subsubsection{ALP injection}

To test the analysis, we add a simulated ALP signal with a known coupling to one measurement of our low-frequency data and analyse the result. The signal is generated from Eq.~\eqref{eq:Bpseudo_final} with $N_\text{ALP}=100$ oscillators at $f_a=6$~kHz, with velocities and phases drawn from their distributions. The recovered coupling is
\begin{align}
	g_\text{ae, measured} &= \sqrt{\max(0,P_\text{measured} - \mathbb{E}_\text{noise})},
\end{align}
where $P_\text{measured}$ is the combined power of Eq.~\eqref{eq:Frobenius}; in the notation of the pseudo code, $g_\text{ae, measured}[n]=\sqrt{\max(0,P_{gae}[n] - \mu)}$. If the measured power is below the noise mean, we set $g_\text{ae, measured}=0$.

Main Fig.~\ref{fig:analysis} shows the recovered coupling against the injected coupling. Even for injected couplings below one standard deviation of the noise, a nonzero coupling is recovered. This happens because, at this particular frequency, the noise happens to fluctuate below its mean. At a frequency where the noise fluctuates above its mean, the recovered coupling would instead level off at the value corresponding to that excess power.

\begin{figure*}[ht]
	\includegraphics{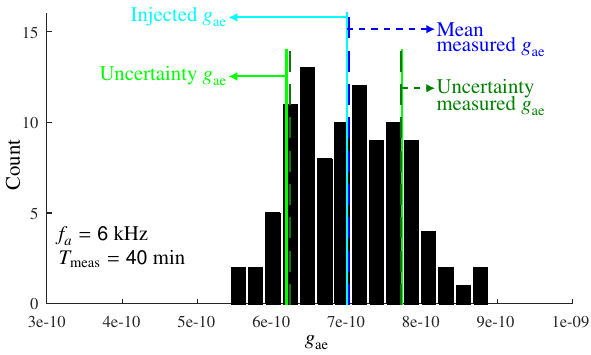}
	\caption{\label{fig:Agaes}Recovered coupling for $100$ simulated data sets, each containing an ALP with $g_\text{ae}=7\times10^{-10}$. Dashed lines: mean and spread of the recovered couplings. Solid lines: injected coupling and its predicted uncertainty.}
\end{figure*}

To quantify the spread caused by the stochastic nature of the ALP field, we generate $100$ data sets with the same injected coupling and analyse each of them, see \cref{fig:Agaes}. The mean recovered coupling agrees with the injected value, and the spread agrees with the uncertainty predicted from Eq.~\eqref{eq:VAR_besquid}. Since this equation gives the uncertainty in power, the corresponding uncertainty in coupling strength follows from a square root; for example, the upper uncertainty is $\sqrt{g_\text{ae}^2+\sqrt{\mathbb{VAR}\left(P_\text{n+a}\right)}}$.

\subsubsection{Candidates}
\label{ASSS:candidates}

\begin{figure*}[h]
	\includegraphics{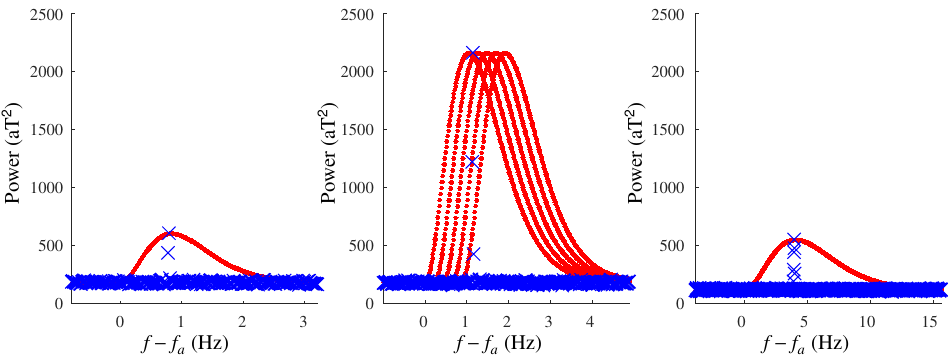}
	\caption{\label{AFigure:candidates}Averaged power spectra (blue crosses) for a single measurement run ($10$~MHz data) around the frequency of the remaining candidates. Lineshapes of the corresponding candidates are superimposed (red dots). (Left) For $f_a=800011.2583$~Hz. (Middle) For $f_a=1000010.458$~Hz, $f_a=1000010.675$~Hz, $f_a=1000010.892$~Hz, $f_a=1000011.108$~Hz and $f_a=1000011.325$~Hz. (Right) For $f_a=3902436.392$~Hz. Note that we analysed the results for the SHM here, looking at e.g. streams might consider these still as candidates, amongst others.}
\end{figure*}

For the remaining seven candidates, the expected lineshapes are drawn on a backdrop of a power spectrum of one of the $11$ measurement runs in Fig.~\ref{AFigure:candidates}. This shows the difference in linewidths between the measured data and what it should have been were it an axion.

\section{Transduction of a spin-only pseudomagnetic field by a conducting soft-magnetic shield}
\label{AS:transduction}

In this Appendix we derive the transfer function $\mc{T}(\omega)$ of Eq.~\eqref{eq:transfer-function-definition} for a model shield: a closed spherical shell of soft-magnetic material with inner radius $a=R$, outer radius $b=R+d$, relative permeability $\mu$ (possibly complex, $\mu=\mu'+i\mu''$) and conductivity $\sigma$. The shell is driven either by a real, spatially uniform magnetic field $\bs{B}_0$ or by a spatially uniform pseudomagnetic field $\bs{B}_a=\mu_0\bs{H}_a$ that acts on electron spins only (the ALP field is uniform over the room, see Methods). We use SI units, the time dependence $e^{-i\omega t}$ with $\omega$ the angular frequency of the field, and the quasistatic approximation ($R\ll c/\omega$, displacement current neglected). We define
\begin{equation}
 k=\frac{1+i}{\delta_s},\qquad \delta_s=\sqrt{\frac{2}{\omega\mu_0\mu\sigma}},
\label{eq:k}
\end{equation}
where $\delta_s$ is the skin depth, and follows that $k^2=i\omega\mu_0\mu\sigma$. Reference parameters, chosen to approximate the PTB ZUSE MSR, are $R=1.25$\,m, $d=3$\,mm, $\mu=45000+1800i$ and $\sigma=1.5\times10^{6}$\,S/m~\cite{storm2017ultra}.

\subsection{Static response to a real field}
The shield is placed in a uniform applied field $\bs{H}_0=H_0\hat{\bs z}$.

In the static case ($\omega=0$) no free currents flow, so $\bs{\nabla}\times\bs{H}=0$ and we can write $\bs{H}=-\bs{\nabla}\Phi$. Within each region $\mu$ is constant, so $\bs{\nabla}\cdot\bs{B}=\mu_0\mu\,\bs{\nabla}\cdot\bs{H}=0$ reduces to Laplace's equation, $\nabla^2\Phi=0$. Its general axially symmetric solution is a sum of terms $\left(r^l,\ r^{-(l+1)}\right)P_l(\cos\theta)$, where $P_l$ is the Legendre polynomial of order $l$. The applied field, $\Phi\to-H_0z=-H_0r\cos\theta$ at infinity, is a pure $l=1$ term, and the boundary conditions do not introduce different $l$ terms, so only $l=1$ is excited. In each region $\Phi$ is therefore a combination of a uniform field ($\propto r\cos\theta$) and a dipole field ($\propto\cos\theta/r^2$):
\begin{align}
r<a:&\quad \Phi=-H_{\rm in}\,r\cos\theta, \\
a<r<b:&\quad \Phi=\left(-\beta r+\frac{\gamma}{r^2}\right)\cos\theta, \\
r>b:&\quad \Phi=\left(-H_0 r+\frac{m}{r^2}\right)\cos\theta .
\end{align}
The dipole term is absent in the cavity because it diverges at $r=0$; outside, the uniform term is fixed by the applied field and $m$ is the dipole induced in the shield. The field inside the shield $H_{\rm in}$ is uniform.

At $r=a$ and $r=b$, the tangential component of $\bs{H}$ (equivalently $\Phi$) and the normal component of $\bs{B}$ (equivalently $\mu\,\partial_r\Phi$) are continuous:
\begin{align}
\label{eq:Sstaticderivation1}
r=a:&\quad H_{\rm in}=\beta-\frac{\gamma}{a^3},\qquad
         H_{\rm in}=\mu\left(\beta+\frac{2\gamma}{a^3}\right),\\
r=b:&\quad H_0-\frac{m}{b^3}=\beta-\frac{\gamma}{b^3},\qquad
         H_0+\frac{2m}{b^3}=\mu\left(\beta+\frac{2\gamma}{b^3}\right)\,.
         \label{eq:Sstaticderivation2}
\end{align}

Solving this set of equations gives
\begin{equation}
S\equiv\frac{H_0}{H_{\rm in}}
=1+\frac{2}{9}\,\frac{(\mu-1)^2}{\mu}\left(1-\frac{a^3}{b^3}\right)
\simeq1+\frac{2}{3}\,\frac{\mu d}{R}\qquad(d\ll R,\ \mu\gg1),
\label{eq:Sstatic}
\end{equation}
where we used $1-a^3/b^3\simeq3d/R$ for a thin wall.

\subsection{Static response to a spin-only pseudomagnetic field}
If the magnetisation of the shield is mainly due to electron spins and not to orbital moment, the spins respond to the pseudomagnetic field $\bs{H}_a$ the same as they would to a real field. The magnetisation can be defined as  $\bs{M}=\chi(\bs{H}+\bs{H}_a)$ in the wall ($\chi=\mu-1$) and $\bs{M}=0$ elsewhere. 
Note that $\bs{H}_a$ is homogeneous over the whole shielded volume for the frequency range of interest.

The real fields obey $\bs{\nabla}\times\bs{H}=0$, $\bs{\nabla}\cdot\bs{B}=0$, $\bs{B}=\mu_0(\bs{H}+\bs{M})$ and $\bs{H}\to0$ at infinity. We define $\bs{H}'\equiv\bs{H}+\bs{H}_a$, with the following properties:
\begin{equation}
\bs{B}=\mu_0\mu(\bs{r})\,\bs{H}'-\bs{B}_a\ \ \text{everywhere},\qquad \bs{\nabla}\cdot\big(\mu(\bs{r})\bs{H}'\big)=0,\qquad \bs{H}'\to\bs{H}_a\ \ (r\to\infty).
\end{equation}
These are the same equations as for the previous case. At every point,
\begin{equation}
\bs{B}_{\rm SQUID}+\bs{B}_a=\bs{B}_{\rm real+ pseudo}=\bs{B}_a/S,
\qquad
\bs{B}_{\rm SQUID}=\mc{T}_{\rm static}B_a
\end{equation}
\begin{equation}
\mc{T}_{\rm static}=-\left(1-\frac{1}{S}\right).
\label{eq:Tstatic}
\end{equation}
This result is general and does not rely on the use the spherical symmetry as in the previous subsection. For the reference shell $\mc{T}_{\rm static}\approx-0.986$. 
Note also that a spin-based sensor in the cavity would see both real and pseudo fields, resulting in a suppression given by the shielding $\bs{B}_a+\bs{B}_{\rm cav}=\bs{B}_a/S$. The shield screens the effect of the pseudomagnetic field on spins exactly as it screens a real field, whereas a SQUID sees $\bs{B}_{\rm SQUID}\approx-\bs{B}_a$. 

\subsection{Real AC field with finite conductivity}

We now let the applied field oscillate, $\bs{B}_0(t)=B_0\hat{\bs z}\,e^{-i\omega t}$, and include the finite conductivity $\sigma$ of the wall. The shield is small compared to the free-space wavelength ($R\ll c/\omega$), and in the metal the conduction current dominates the displacement current ($\omega\epsilon_0\ll\sigma$). In this quasistatic limit the fields in the wall obey
\begin{equation}
\bs{\nabla}\times\bs{H}=\sigma\bs{E},\qquad
\bs{\nabla}\times\bs{E}=i\omega\bs{B},\qquad
\bs{B}=\mu_0\mu\bs{H}.
\label{eq:maxwell}
\end{equation}
The oscillating field induces eddy currents in the wall, so $\bs{H}$ is no longer curl-free and the scalar potential of the static case cannot be used. We work instead with the vector potential, $\bs{B}=\bs{\nabla}\times\bs{A}$.

The applied field and the shield are both symmetric about the $z$ axis, so the induced currents can only circulate around it. The vector potential is therefore azimuthal and has the angular dependence of a uniform field,
\begin{equation}
\bs{A}=A(r)\sin\theta\,\hat{\bs{\varphi}} .
\end{equation}
This satisfies $\bs{\nabla}\cdot\bs{A}=0$, and since no charge accumulates, the electric
field is $\bs{E}=i\omega\bs{A}$: all currents are azimuthal. Taking the curl gives the
field components
\begin{equation}
B_r=\frac{2A}{r}\cos\theta,\qquad
B_\theta=-D\sin\theta,\qquad
D\equiv\frac{1}{r}\frac{d}{dr}\big(rA\big),
\label{eq:BfromA}
\end{equation}
so that $A$ describes the normal and $D$ the tangential component of the field.

Combining Eq.~\eqref{eq:maxwell} with $\bs{E}=i\omega\bs{A}$ gives $\bs{\nabla}\times\bs{\nabla}\times\bs{A}=k^2\bs{A}$, with $k^2=i\omega\mu_0\mu\sigma$, i.e., $k=(1+i)/\delta_s$ with skin depth
$\delta_s=\sqrt{2/(\omega\mu_0\mu\sigma)}$. For the azimuthal ansatz this becomes the spherical Bessel equation of order $l=1$, whose solutions are spherical Hankel functions:
\begin{equation}
A''+\frac{2}{r}A'-\frac{2}{r^2}A+k^2A=0,\qquad
A=C_+h_1^{(1)}(kr)+C_-h_1^{(2)}(kr),\qquad
h_1^{(1,2)}(x)=-e^{\pm ix}\,\frac{x\pm i}{x^2}.
\label{eq:hankel}
\end{equation}
In vacuum ($\sigma=0$, so $k=0$) the same equation has the solutions $r$ and $1/r^2$, a uniform field and a dipole field. The interior of the shield contains only the uniform field, $A=\tfrac12B_{\rm in}r$, while outside the applied field is accompanied by an induced dipole, $A=\tfrac12B_0r+m/r^2$.

Continuity of $A$ (normal $\bs{B}$) and of $D/\mu$ (tangential $\bs{H}$), after eliminating $B_{\rm in}$ and $m$, gives the two conditions
\begin{equation}
\left.\frac{D}{\mu}-\frac{2A}{a}\right|_{r=a}=0,\qquad \left.\frac{D}{\mu}+\frac{A}{b}\right|_{r=b}=\frac{3}{2}B_0,\qquad B_{\rm in}=\frac{2A(a)}{a},
\label{eq:bc-real}
\end{equation}
which determine $C_\pm$. For a thin wall ($d\ll R$) one finds
\begin{equation}
S=\cos kd+\frac{2\mu}{3kR}\sin kd-\frac{kR}{3\mu}\sin kd ,
\label{eq:Sthin}
\end{equation}
which agrees with the exact solution to $O(d/R)$ and reduces to Eq.~\eqref{eq:Sstatic} for $kd\to0$. The three terms take into account the diffusion of the field through the wall, magnetic flux shunting by the wall, and eddy currents circulating around the whole shield. 
For the reference parameters $\delta_s=d$ at $\approx0.4$\,Hz, and the whole-shell eddy currents become significant at $\approx5$\,kHz.

\subsection{AC pseudomagnetic field}
For an AC pseudomagnetic field, the magnetisation inside the wall is
$\bs{M}=\chi(\bs{H}+\bs{H}_a)$, which  gives $\bs{B}=\mu_0\mu\bs{H}'$ with $\bs{H}'\equiv\bs{H}+\eta\bs{H}_a$ and $\eta=\chi/\mu$. Faraday's and Amp\`ere's laws involve only real fields, $\bs{\nabla}\times\bs{E}=i\omega\bs{B}$ and $\bs{\nabla}\times\bs{H}'=\bs{\nabla}\times\bs{H}=\sigma\bs{E}$, so $A$ again obeys Eq.~\eqref{eq:hankel}. The pseudomagnetic field enters only through the tangential boundary condition, $H_t=H'_t-\eta H_{a,t}$:
\begin{equation}
\left.\frac{D}{\mu}-\frac{2A}{a}\right|_{r=a}=\eta B_a,\qquad \left.\frac{D}{\mu}+\frac{A}{b}\right|_{r=b}=\eta B_a .
\label{eq:bc-pseudo}
\end{equation}
Solving the equations for these boundary conditions and assuming that the wall is thin gives a transduction factor of
\begin{equation}
\mc{T}(\omega)=-\frac{2\eta}{3}\,\frac{\frac{\mu}{kR}\sin kd+\cos kd-1}{S(\omega)}
=-\eta\left[1-\frac{1}{S}+\frac{1-\cos kd+\frac{kR}{\mu}\sin kd}{3S}\right],
\label{eq:Tthin}
\end{equation}
with $S(\omega)$ from Eq.~\eqref{eq:Sthin}. For $kd\to0$ this reduces to Eq.~\eqref{eq:Tstatic}. For $d\gg\delta_s$ the exponentially large factor common to numerator and $S$ cancels and
\begin{equation}
\mc{T}\to-\frac{\Lambda}{1+\Lambda},\qquad \Lambda=(1+i)\frac{\mu\delta_s}{R}=\frac{1+i}{R}\sqrt{\frac{2\mu}{\omega\mu_0\sigma}},
\label{eq:Thf}
\end{equation}
independent of $d$. For $|\Lambda|\ll1$, $|\mc{T}|\propto\omega^{-1/2}$ and the phase lag of the shield magnetisation respect to the pseudomagnetic field approaches $45^\circ$.

The pseudomagnetic field is not screened and drives the spins throughout the wall. The resulting oscillating magnetisation produces real flux in the wall; its time variation induces eddy currents that confine this flux to skin layers. Only the inner skin layer generates the real magnetic field inside. In contrast to the real-field case, there is no exponential attenuation across the wall, but the transduction is no longer close to unity once $\mu\delta_s\lesssim R$.

\end{document}